\ifdefined\XeTeXversion\else
  \ifdefined\pdfoutput\pdfoutput=1\relax\fi
\fi
\documentclass[
  aps,
  prd,
  reprint,
  floatfix,
  superscriptaddress,
  amsmath,
  amssymb
]{revtex4-2}

\usepackage{graphicx}
\usepackage{bm}
\usepackage{booktabs}
\usepackage{pgfplots}
\pgfplotsset{compat=1.18}
\usetikzlibrary{arrows.meta,positioning,fit,backgrounds}
\definecolor{figblue}{HTML}{1F4E9C}
\definecolor{figorange}{HTML}{D9730D}
\usepackage[colorlinks=true,linkcolor=blue,citecolor=blue,urlcolor=blue]{hyperref}

\graphicspath{{images/}}

\newcommand{\amp}{\mathcal{M}}
\newcommand{\basisamp}{\mathcal{A}}
\newcommand{\GeV}{\mathrm{GeV}}
\newcommand{\keV}{\mathrm{keV}}
\newcommand{\MeV}{\mathrm{MeV}}
\newcommand{\TeV}{\mathrm{TeV}}
\newcommand{\dd}{\mathrm{d}}

\begin{document}

\title{IRIS: A Dark Matter Model from LZ Data via Agentic Amplitude Search}

\author{Peiran Liu}
\email{peiran\_liu@brown.edu}
\affiliation{Department of Physics, Brown University, Providence, Rhode Island 02912, USA}

\author{Wenrong Sun}
\email{wenrongsun@moduliscience.com}
\affiliation{Department of Physics, Brown University, Providence, Rhode Island 02912, USA}

\affiliation{Moduli Science Limited, Central, Hong Kong}

\date{\today}

\begin{abstract}
LZ reported a candidate nuclear recoil with a reconstructed energy of $248\,\keV$. We search for dark matter--nucleon amplitudes that explain this event: an artificial-intelligence agent proposes on-shell amplitudes, and a deterministic code fits their recoil spectra with an approximate likelihood constructed from public LZ data. The search finds a model that we call IRIS (Inelastic Recoils from Interfering Scalars). At its best-fitting point, the IRIS benchmark, a $156\,\GeV$ Dirac particle scatters into a state $170\,\keV$ heavier. A scalar contact term interferes with two scalar exchanges of masses 11 and $91\,\MeV$, producing a high-energy lobe at 200--$260\,\keV$ that covers the candidate energy and a low-energy lobe peaking near $38\,\keV$. For the full spectrum, background-only simulations give a significance of $2.9\sigma$ for a scan over dark matter mass and splitting, or $2.5\sigma$ when we remove the Gaussian charge-yield constraint used to model the $^{124}$Xe background. The benchmark predicts about 2.5 nuclear recoils per tonne-year in xenon at 30--$55\,\keV$, with a June rate about seven times the December rate, and no scattering on argon.
\end{abstract}

\maketitle

\section{Introduction}
\label{sec:intro}

Galactic dynamics, gravitational lensing and the cosmic microwave background provide evidence for dark matter across a wide range of scales~\cite{BertoneHooperSilk2005,Planck2018VI}. In a direct-detection experiment, the nuclear-recoil spectrum depends on the mass and spin of the incident particle and on how it couples to the target.

After extending its nuclear-recoil search window to approximately $270\,\mathrm{keV}$, the LUX-ZEPLIN (LZ) collaboration reported a candidate event with reconstructed recoil energy $E_R^{\rm rec}=248\pm23\,\mathrm{(stat)}\pm23\,\mathrm{(sys)}\,\mathrm{keV}$ in a $2.84$ tonne-year exposure.
The largest local significance among the tested interaction models was $3.4\sigma$, corresponding to a global significance of $2.6\sigma$ after accounting for the look-elsewhere effect~\cite{LZExtended2026}. Proposed interpretations rely on mechanisms that enhance the recoil
spectrum at high energies. One example is endothermic scattering of a thermal higgsino with a mass near $1.1\,\mathrm{TeV}$ and a splitting of several hundred keV between its neutral states; the inferred splitting is sensitive to the high-velocity tail of the local dark matter velocity
distribution~\cite{FanReece2026Higgsino}. Other proposals include inelastic singlet--doublet scalar dark matter~\cite{Bandyopadhyay2026LZ} and light boosted dark matter, which can produce the signal through either momentum-dependent elastic scattering or inelastic scattering near threshold~\cite{Alhazmi2026BoostedLZ}. These interactions predict very different rates at lower energies, where xenon data provide a second test of the same amplitude.

\begin{figure*}[t]
  \centering
  \includegraphics{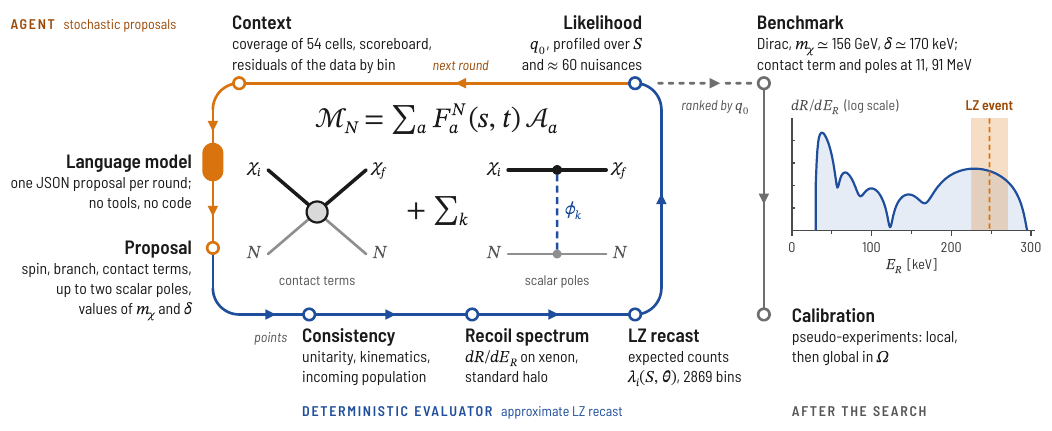}
  \caption{Overview of the analysis. A language model (orange) proposes on-shell amplitudes, sketched in the center as contact terms plus the exchange of scalars $\phi_k$. A deterministic evaluator (blue) checks each parameter point, computes its recoil spectrum and fits the LZ data, and the result is returned to the model. The plot shows the recoil spectrum of the IRIS benchmark, with the energy of the LZ event marked.}
  \label{fig:overview}
\end{figure*}

In this work, we compare scattering hypotheses at the level of on-shell amplitudes rather than Lagrangians, whose description of a given process is not unique~\cite{Criado2019FieldRedefinitions,Ma2023OnShellEFT}. For specified external states, we expand the dark matter--nucleon amplitude in a basis of independent covariant spin
structures~\cite{ArkaniHamed2021Amplitudes,Durieux2020ContactTerms}. The dynamics is encoded in scalar coefficient functions, for which we consider contact terms and scalar $t$-channel poles, subject to Hermiticity and partial-wave unitarity (Sec.~\ref{sec:consistency}). Unlike the $S$-matrix bootstrap~\cite{Paulos2017SMatrixII,Kruczenski2022SMatrixBootstrap}, which bounds the space of amplitudes with analyticity, crossing and unitarity, we impose only these two conditions and let the data fix the coefficients, without reference to a Lagrangian (Appendix~\ref{app:amplitudes}). An artificial-intelligence (AI) agent proposes candidate amplitudes, and a deterministic code fits their recoil spectra using an approximate likelihood constructed from public LZ data (Fig.~\ref{fig:overview}). Appendix~\ref{sec:agent} describes the search.

We call our two-mediator model IRIS (Inelastic Recoils from Interfering Scalars). In IRIS, an incoming Dirac particle scatters into a heavier Dirac state through a scalar contact interaction and two scalar mediators. At the best-fitting point found in the search, the \emph{IRIS benchmark}, $m_\chi=156\,\GeV$, $\delta\simeq+170\,\keV$ and the mediator masses are $11$ and $91\,\MeV$. Interference produces a lobe at 200--$260\,\keV$ that covers the LZ candidate energy. The low-energy lobe peaks near $38\,\keV$. Before detector selection, 85\% of all predicted xenon recoils lie between 30 and $55\,\keV$. In a scan over mass and splitting, the full spectrum gives a global significance of $2.9\sigma$. Removing the Gaussian constraint derived from single L-shell vacancies weakens support for the low-energy lobe and reduces this significance to $2.5\sigma$ (Sec.~\ref{sec:significance}).

IRIS is testable with existing data. The benchmark predicts about $2.5$ nuclear recoils per tonne-year between $30$ and $55\,\keV$, within the energy range of standard xenon searches for weakly interacting massive particles (WIMPs). For the reference halo, the June rate in the low-energy
lobe is about seven times the December rate. At the mean detector speed, the xenon spectrum ends near $300\,\keV$. The transition is kinematically closed on argon (Sec.~\ref{sec:predictions}).

Section~\ref{sec:amplitudes} defines the amplitudes and the recoil spectrum. Section~\ref{sec:analysis} describes the data and the statistical treatment. Section~\ref{sec:results} presents the benchmark,
the contributions of its two lobes to the fit, its significance and parameter ranges, its predictions and the constraints on its Lagrangian realizations. Section~\ref{sec:conclusions} concludes. The appendices give the conventions, the statistical calibration, the validation of the recast, the profile-likelihood scans, candidate Lagrangians with the constraints on them, a comparison with the thermal higgsino and the agent search.

\section{Amplitude-first framework}\label{sec:amplitudes}

\subsection{Physical setup and amplitude representation}\label{sec:setup}
We consider the scattering process $\chi_i(p)+N(k)\to\chi_f(p')+N(k')$, where $N$ denotes a proton or neutron and all external particles are on-shell. We write $m_\chi\equiv m_{\chi_i}$ for the incoming mass and define the mass splitting as $\delta=m_{\chi_f}-m_\chi$, so that $\delta>0$ corresponds to endothermic scattering, $\delta<0$ to exothermic scattering, and $\delta=0$ to elastic scattering. For a given choice of external particles and their spins, we write the nucleon amplitude as
\begin{equation}
  \amp_N = \sum_a F_a^N(s,t)\,\basisamp_a,
  \label{eq:nucleon-amplitude}
\end{equation}
where $s=(p+k)^2$ and $t=(p'-p)^2$. The covariant structures $\basisamp_a$ carry the dependence on the external spin states. The Lorentz-invariant functions $F_a^N(s,t)$ specify the strength and kinematic dependence of each contribution. They may differ for protons and neutrons.

The incoming and outgoing dark states have the same spin $j_\chi$ and may differ in mass. We denote the spin covariants by $\basisamp_a^{(j_\chi)}$, with a separate index set for complex scalars ($j_\chi=0$), Dirac fermions ($j_\chi=\tfrac12$), and massive complex vectors ($j_\chi=1$).
IRIS has Dirac dark matter (Sec.~\ref{sec:results}), so we give the Dirac basis here and the scalar and vector bases in Appendix~\ref{app:amplitudes}.

We use the metric signature $(+,-,-,-)$, $\gamma_5=i\gamma^0\gamma^1\gamma^2\gamma^3$, Dirac spinors normalized to $\bar uu=2m$ and polarization vectors normalized to $\varepsilon^*\!\cdot\varepsilon=-1$. It is convenient to define
\begin{align}
  M_+ &\equiv m_{\chi_i}+m_{\chi_f}, &
  q^\mu &\equiv p^\mu-p'^\mu=k'^\mu-k^\mu, \\
  K_\chi &\equiv (p+p')/M_+, &
  K_N &\equiv (k+k')/(2m_N).
\end{align}
Thus $q_\mu q^\mu=t$. Here, $m_N$ is the nucleon mass, for which we use the average value $m_N=0.9389\,\GeV$ for both protons and neutrons. For a dimensionless four-vector $K$, let
\begin{align}
  \Gamma_S(K)&=\mathbf{1},       &
  \Gamma_P(K)&=i\gamma_5,\\
  \Gamma_V(K)&=K_\mu\gamma^\mu, &
  \Gamma_A(K)&=K_\mu\gamma^\mu\gamma_5 .
\end{align}
We use the label set $\mathcal B=\{S,P,V,A\}$. The four nucleon bilinears common to all three spin sectors are
\begin{equation}
  B_b^N \equiv
  \bar u_N(k')\,\Gamma_b(K_\chi)\,u_N(k),
  \qquad b\in\mathcal B .
\end{equation}
The nucleon vector and axial bilinears are contracted with $K_\chi$, while the dark fermion vector and axial bilinears defined below are contracted with $K_N$.

\emph{Dirac fermion (\(j_\chi = 1/2\)).} For Dirac dark matter we define the four dark fermion bilinears
\begin{equation}
  B_r^\chi \equiv
  \bar u_{\chi_f}(p')\,\Gamma_r(K_N)\,u_{\chi_i}(p),
  \qquad r\in\mathcal B .
\end{equation}
The index is the ordered pair $a=(r,b)$, and the covariants are
\begin{equation}
  \basisamp_{rb}^{(1/2)} = B_r^\chi B_b^N,\qquad (r,b)\in\mathcal B\times\mathcal B .
\end{equation}
For a fixed nucleon species and generic noncollinear kinematics, the initial and final spin spaces each have dimension $2(2j_\chi+1)$, so there are $[2(2j_\chi+1)]^2$ independent spin transitions: $4$, $16$ and $36$ for $j_\chi=0,1/2,1$. The covariants defined above and in Appendix~\ref{app:amplitudes} span them. Each covariant has mass dimension two and its coefficient $F_a^N(s,t)$ has mass dimension $-2$ with our normalization.

\subsection{Coefficient functions and consistency conditions}\label{sec:consistency}

Each local contact interaction and each exchanged mediator can contribute to the same coefficient $F_a^N$ of Eq.~\eqref{eq:nucleon-amplitude}. We write
\begin{equation}
  F_a^N(s,t)=F_{a,{\rm c}}^N(s,t)+\sum_k F_{a,k}^N(s,t).
  \label{eq:F-decomposition}
\end{equation}
The sum runs over the scalar mediators exchanged in the $t$ channel, of which we allow at most two. Each term is obtained by expanding its spin structure in the basis of Sec.~\ref{sec:setup}.
For a structure $\mathcal T$, we write $\mathcal T=\sum_a[\mathcal T]_a\,\basisamp_a$ at generic kinematics, where $[\mathcal T]_a$ denotes the coefficient multiplying $\basisamp_a$.

For the contact term, we choose local spin structures $\mathcal T_\ell$ and assign each a polynomial
$P_\ell^N(x)=d_{\ell,0}^N+d_{\ell,1}^N x$, with $x=-t/\Lambda_{\rm ref}^2$ and $\Lambda_{\rm ref}=0.25\,\GeV$. The contact coefficient is then
\begin{equation}
  F_{a,{\rm c}}^N(s,t)=C\sum_\ell P_\ell^N(x)\,[\mathcal T_\ell]_a .
  \label{eq:contact}
\end{equation}
The polynomial coefficients are real and dimensionless and may differ for protons and neutrons. The common normalization $C$ has units of $\GeV^{-2}$.

For exchange of a scalar of mass $m_k$, the numerator is the product of its dark vertex \(G_k^\chi\) and its nucleon vertex $G_k^N$. Its contribution to the coefficient of $\basisamp_a$ is therefore
\begin{equation}
  F_{a,k}^N(s,t)=\frac{[G_k^\chi G_k^N]_a}{m_k^2-t}.
  \label{eq:pole}
\end{equation}

The case used below is Dirac dark matter with a single contact structure $\mathcal T_{SS}=\basisamp_{SS}^{(1/2)}=B_S^\chi B_S^N$ and purely scalar
vertices. Here, $[\mathcal T_{SS}]_{SS}=1$ and $[G_k^\chi G_k^N]_{SS}=g_{\chi,k}^S g_{N,k}^S$. Substituting these coefficients into Eq.~\eqref{eq:F-decomposition} gives
\begin{equation}
  F_{SS}^N(t)=C\bigl(d_{SS,0}^N+d_{SS,1}^N x\bigr)
    +\sum_k\frac{g_{\chi,k}^S g_{N,k}^S}{m_k^2-t},
  \label{eq:F-ss-example}
\end{equation}
where \(g_{\chi,k}^S\) and \(g_{N,k}^S\) are the dimensionless scalar couplings of mediator \(k\) to the dark fermion and to nucleon \(N\), respectively. The full amplitude in this case is
$\amp_N=F_{SS}^N(t)\,\basisamp_{SS}^{(1/2)}$. For $|t|\ll m_k^2$, the propagator reduces to $1/m_k^2$ at leading order. For \(|t|\gtrsim m_k^2\), its momentum dependence can change the shape of the recoil spectrum.

For a given set of interactions, each parameter point specifies the contact coefficients, mediator masses, and coupling products, together with the incoming mass \(m_\chi\) and the splitting \(\delta\). These choices fix the shape of the recoil spectrum, and its normalization is fitted. We assume that the incoming state supplies the local dark matter density. If the proposed amplitude predicts $S_{\rm ref}>0$ selected signal events, the fit rescales the amplitude as $\amp_N\to\alpha\amp_N$, with
\begin{equation}
  \alpha^2=S/S_{\rm ref},
  \label{eq:alpha}
\end{equation}
where $\alpha\geq0$ and $S$ is the fitted number of signal events (Sec.~\ref{sec:likelihood}).

We require tree-level Hermiticity: the spin matrix of the reverse transition, $\chi_fN\to\chi_iN$, must equal the Hermitian conjugate of the forward one at interchanged momenta. With the factor $i$ in $\Gamma_P$, each bilinear of Sec.~\ref{sec:setup} transforms into its complex conjugate under this interchange. Using the same real coefficients $F_a^N$ for the forward and reverse transitions
therefore satisfies this condition. For endothermic scattering, the transition must be kinematically accessible on at least one xenon isotope for the adopted halo model. Partial-wave unitarity bounds the normalization of the amplitude and hence $S$ (Appendix~\ref{app:coefficients-checks}).

\subsection{From amplitudes to recoil spectra}\label{sec:observables}

At halo velocities, we expand the nucleon amplitude in nonrelativistic operators \(\mathcal O_i\)~\cite{Fitzpatrick2013EFT,Anand2014Responses},
\begin{equation}
  \amp_N=4m_\chi m_N\sum_i c_i^N(q^2)\,\mathcal O_i+\dots,
  \label{eq:nr-matching}
\end{equation}
with \(N=p,n\). From here on, $q\equiv\sqrt{-t}$ denotes the magnitude of the momentum transfer. The scalar--scalar term in Eq.~\eqref{eq:F-ss-example} gives only \(\mathcal O_1=\mathbf{1}\) at leading nonrelativistic order. For the fitted amplitude \(\alpha\amp_N\) of Eq.~\eqref{eq:alpha}, its coefficient is \(c_1^N(q^2)=\alpha F_{SS}^N(-q^2)\). For this velocity-independent operator, the mass splitting \(\delta\) affects the recoil spectrum only through the minimum incoming speed in
Eq.~\eqref{eq:vmin}. Appendix~\ref{app:amplitudes} treats operators with
explicit velocity dependence.

For isotope \(T\) of mass \(m_T\) and spin \(J_T\), we have $\amp_T=4m_\chi m_T\widehat\amp_T$. The spin-averaged squared amplitude is
\begin{equation}
  \overline{|\widehat\amp_T|^2}=\frac{4\pi}{2J_T+1}
  \sum_X\sum_{\tau,\tau'=0,1}R_X^{\tau\tau'}\,W_{X,T}^{\tau\tau'}(q).
  \label{eq:responses}
\end{equation}
The factors \(R_X^{\tau\tau'}\) combine the nucleon coefficients in the isoscalar and isovector channels (indices \(\tau,\tau'=0,1\)), including rank-two dark-spin terms for vector dark matter where applicable, and \(W_{X,T}^{\tau\tau'}\) is the nuclear response of type \(X\). Summing over the isotopes of natural xenon gives the rate per unit xenon mass, time and true recoil energy \(E_R\),
\begin{equation}
  \frac{\dd R}{\dd E_R}=\sum_T\frac{N_T\rho_\chi m_T}{2\pi m_\chi}
  \int_{v>v_{\min}}\!\dd^3v\,
  \frac{f_{\rm lab}(\bm v)}{v}\,\overline{|\widehat\amp_T|^2},
  \label{eq:rate}
\end{equation}
where \(N_T\) is the number of nuclei of isotope \(T\) per unit xenon mass and \(\rho_\chi\) is the local dark matter density. For a recoil with $q=\sqrt{2m_TE_R}$, the minimum incoming speed is~\cite{TuckerSmithWeiner2001}
\begin{equation}
  v_{\min}(E_R)=\frac{1}{\sqrt{2m_TE_R}}
  \left|\frac{m_TE_R}{\mu_T}+\delta\right|,
  \label{eq:vmin}
\end{equation}
with \(\mu_T=m_\chi m_T/(m_\chi+m_T)\).

We use the standard halo velocity distribution in the detector frame,
\begin{equation}
  f_{\rm lab}(\bm v)=\frac{1}{N_{\rm esc}}\,
  e^{-|\bm v+\bm v_{\rm lab}|^2/v_0^2}\,
  \Theta\bigl(v_{\rm esc}-|\bm v+\bm v_{\rm lab}|\bigr),
  \label{eq:shm}
\end{equation}
where \(N_{\rm esc}\) normalizes the distribution to unity, \(v_0\) is the most probable Galactic-frame speed, \(v_{\rm esc}\) is the escape speed, and \(\bm v_{\rm lab}\) is the detector velocity. We take $(v_0,v_{\rm esc},v_{\rm lab})=(220,544,232)\,\mathrm{km/s}$ and $\rho_\chi=0.3\,\GeV\,\mathrm{cm}^{-3}$; the largest speed in the detector frame is $v_{\max}\equiv v_{\rm esc}+v_{\rm lab}=776\,\mathrm{km/s}$. For an endothermic transition (\(\delta>0\)) on isotope \(T\), the minimum of \(v_{\min}\) over \(E_R\) is \(\sqrt{2\delta/\mu_T}\), reached at $E_R=\delta\mu_T/m_T$. The transition is therefore possible only for
\begin{equation}
  \delta\le\delta_{\max}(m_\chi)\equiv\tfrac12\mu_Tv_{\max}^2 ,
  \label{eq:deltamax}
\end{equation}
evaluated for the heaviest isotope of the target, \(^{136}\)Xe for xenon. Appendix~\ref{app:recoil-inputs} gives the numerical inputs and the matching checks.

\section{Data, forward model and statistical treatment}\label{sec:analysis}

\subsection{LZ data and forward model}\label{sec:data}
We fit the public LZ extended-window data in the two measured signals, corrected scintillation (S1c) and ionization (S2c)~\cite{LZExtended2026,LZExtendedHEPData}. The science sample contains $1710$ events in $220$ live days ($2.84\,$t\,yr). The candidate event enters the fit at its measured coordinates, $\mathrm{S1c}=540$ photons detected (phd) and $\log_{10}(\mathrm{S2c}/\mathrm{phd})=3.967$. Two veto-tagged samples constrain the neutron background, and two control samples constrain accidental coincidences and multiple scatters.

For a science bin $i$, the expected signal of the amplitude before rescaling ($\alpha=1$) is
\begin{equation}
  s_{i,\mathrm{ref}}=\mathcal E\int \dd E_R\,
  \frac{\dd R_{\mathrm{ref}}}{\dd E_R}\,\mathcal K_i(E_R),
  \label{eq:science-signal}
\end{equation}
where $\mathcal E$ is the exposure, $\dd R_{\mathrm{ref}}/\dd E_R$ is the recoil spectrum of Eq.~\eqref{eq:rate}, and $\mathcal K_i(E_R)$ is the probability that a recoil of energy $E_R$ passes the selection and is reconstructed in bin $i$. We obtain $\mathcal K_i$ using a two-dimensional Gaussian response in S1c and $\log_{10}(\mathrm{S2c}/\mathrm{phd})$. Its means and
covariance are matched to NEST~\cite{NESTcode}, and its normalization is set by the published selection efficiency. Summing $s_{i,\mathrm{ref}}$ over the science bins gives $S_{\mathrm{ref}}$ in Eq.~\eqref{eq:alpha}. We reconstruct the response, efficiency, and background templates from public information (Appendix~\ref{app:detector-validation}). The resulting likelihood is an approximate recast of the LZ analysis. Section~\ref{sec:validation} compares our limits and test statistics with the published LZ results.

The fit is sensitive to the double electron capture of $^{124}$Xe at low energies. Enhanced recombination following inner-shell electron capture reduces the ionization signal, shifting some events toward the nuclear-recoil band~\cite{LZ2025InnerShell}. For a single L-shell
vacancy at $5.19\,\keV$, LZ measured a charge yield of $0.877\pm0.035$ times that of a $\beta$ recoil at the same energy. We use this ratio directly for capture from the L and N shells (LN) and propagate it through a recombination model for LL and LM capture (Appendix~\ref{app:detector-validation}). We denote the shift in the single-vacancy ratio, in units of its measured uncertainty, by $L_z$. The reference fit applies a unit Gaussian constraint to $L_z$ (the measured prior). We also fit with a flat prior over $|L_z|\le4$.

\subsection{Likelihood and test statistic}\label{sec:likelihood}
Each of the $2869$ bins of the five samples contributes a Poisson term for its observed count $n_i$, and auxiliary measurements and calibrations constrain the background and detector parameters $\bm\theta$. Up to constants,
\begin{equation}
  -\ln L(S,\bm\theta)=\sum_i\bigl[\lambda_i(S,\bm\theta)
  -n_i\ln\lambda_i(S,\bm\theta)\bigr]+\tfrac12\chi^2_{\rm c}(\bm\theta),
  \label{eq:likelihood}
\end{equation}
where $\lambda_i$ is the expected number of signal and background events in bin $i$ and $\chi^2_{\rm c}$ collects the Gaussian constraints. The signal yield $S$ is the expected number of selected signal events in the science sample; the signal in each veto-tagged sample is the fraction of $S$ that is tagged accidentally. We fit $0\le S\le S_{\max}$, where $S_{\max}$ is the smaller of 100 events and the unitarity bound of Appendix~\ref{app:coefficients-checks}. For a fixed amplitude we test the background-only hypothesis with the one-sided statistic~\cite{Cowan2011Asymptotic}
\begin{equation}
  q_0=2\bigl[\ln L(\hat S,\hat{\bm\theta})
      -\ln L(0,\hat{\hat{\bm\theta}})\bigr],
  \label{eq:q0}
\end{equation}
where $\hat S$ and $\hat{\bm\theta}$ maximize $L$ and $\hat{\hat{\bm\theta}}$ maximizes it at $S=0$. Since all candidates share the same background-only fit, a larger $q_0$ means a better fit to the data. To assign a significance to this improvement, we determine how often background fluctuations alone would give an improvement at least as large (Sec.~\ref{sec:calibration}).

To compare points in a scan over a signal parameter, we use
\begin{equation}
  \Delta\chi^2=q_{0,\rm best}-q_0,
  \label{eq:dchi2}
\end{equation}
the difference between the largest profiled $q_0$ of the scan and its value at a given point. Intervals and regions at $68\%$ and $95\%$ confidence use the asymptotic thresholds $\Delta\chi^2=1$ and $3.84$ for one parameter and $2.30$ and $5.99$ for two~\cite{Cowan2011Asymptotic}.

\subsection{Calibration and validation}\label{sec:calibration}\label{sec:validation}

Few events populate the bins relevant to high-energy recoils, so we calibrate $q_0$ with background-only pseudo-experiments. Using the background-only best-fit parameters, we generate new Poisson bin counts and auxiliary measurements, including calibration measurements, and refit each pseudo-experiment with the same procedure used for the
data~\cite{Cowan2011Asymptotic,ATLASCMS2011Procedure}. For a fixed amplitude, the local $p$ value is the probability of obtaining $q_0\ge q_0^{\rm obs}$ under the background-only hypothesis. We convert $p$ to a one-sided Gaussian significance, $Z=\Phi^{-1}(1-p)$, where $\Phi$ is the standard normal cumulative distribution.

To account for the scan in $m_\chi$ and $\delta$, we fix the interaction structure, mediator masses and coupling ratios after identifying the benchmark. The grid $\Omega$ contains $20$ masses from $10\,\GeV$ to $10\,\TeV$ and 15 splittings per mass, equally spaced in $\delta/\delta_{\max}(m_\chi)$. For the data and each pseudo-experiment, a fast scan ranks the $296$ numerically resolved grid templates and the benchmark. We refit up to three templates: those among the three highest-ranked candidates with a positive scan statistic,
profiling the signal yield and the nuisance parameters. The grid-only statistic $q_{0,\max}$ is the largest $q_0$ among the refitted grid templates, or zero if none improves on background alone. The benchmark participates in the ranking but is excluded from this maximum, because it was optimized on the data. The tail probability $P_0(q_{0,\max}\ge q_{0,\max}^{\rm obs})$ calibrates this scan procedure~\cite{GrossVitells2010} (Appendix~\ref{app:statistics}).

We validate the recast against the published LZ $90\%$ intervals and local significances for a constant isoscalar $\mathcal O_1$ interaction at 20 mass and splitting combinations~\cite{LZExtendedHEPData}, using the LZ halo parameters~\cite{Baxter2021Conventions} (Table~\ref{tab:o1}). At the tested points with
$\delta\ge250\,\keV$, the fit is driven by the $248\,\keV$ event. Our coupling upper limits are 0.88--0.98 times the published values. Our asymptotic local significances range from $2.1$ to $2.8\sigma$, which is $0.5$--$0.8\sigma$ below the LZ values obtained from pseudo-experiments. The background tail also differs. Above $\mathrm{S1c}=500\,\mathrm{phd}$, our background-only fit predicts $0.0035$ events, 86\% of them neutrons, compared with $0.0106\pm0.0008$ quoted by LZ~\cite{LZExtended2026}.

At the tested points with $\delta\le50\,\keV$, where low-energy recoils dominate, our upper limits are weaker than LZ's by factors of 1.6--1.9 with the measured $L_z$ prior and 1.3--1.5 with the flat prior. We therefore report both prior choices for results sensitive to this region.

We also test the Gaussian response approximation with the gains held fixed (Appendix~\ref{app:detector-validation}). Using a non-Gaussian response changes the benchmark $q_0$ by $-4\%$ to $+7\%$ with the measured prior and by $-13\%$ to $+3\%$ with the flat prior, depending on the treatment of the high-S1c electron-recoil background.

\section{An inelastic dark matter interpretation of the LZ recoil candidate}\label{sec:results}

\subsection{Endothermic Dirac dark matter with two scalar mediators}\label{sec:benchmark}
\begin{figure}[tbp]
  \centering
  \begin{tikzpicture}
    \begin{axis}[name=spec, width=0.94\columnwidth, height=0.56\columnwidth,
        ymode=log, xmin=0, xmax=320, ymin=1e-5, ymax=1,
        xlabel={$E_R$ [keV]},
        ylabel={$\dd R/\dd E_R$ [(t\,yr\,keV)$^{-1}$]},
        tick label style={font=\footnotesize}, label style={font=\small}]
      \fill[gray!25] (axis cs:225,1e-5) rectangle (axis cs:271,1);
      \addplot[thick, black] table[x index=0, y index=1]
        {images/c311_true_spectrum.dat};
      \draw[dashed] (axis cs:248,1e-5) -- (axis cs:248,1);
      \node[font=\footnotesize, anchor=east] at (axis cs:222,0.4)
        {LZ event};
      \node[font=\small] at (axis cs:14,0.45) {(a)};
    \end{axis}
    \begin{axis}[at={(spec.below south west)}, anchor=north west,
        yshift=-0.35cm, width=0.94\columnwidth, height=0.56\columnwidth,
        xmin=0.05, xmax=0.35, ymin=-2.6, ymax=3.2,
        domain=0.05:0.35, samples=200,
        xlabel={$q$ [GeV]},
        ylabel={$c_1^N$ [$10^{-6}\,\mathrm{GeV}^{-2}$]},
        tick label style={font=\footnotesize}, label style={font=\small},
        xtick={0.05,0.1,0.15,0.2,0.25,0.3,0.35},
        xticklabel style={/pgf/number format/fixed,
          /pgf/number format/precision=2},
        legend style={font=\footnotesize, draw=none, fill=none,
          at={(0.03,0.03)}, anchor=south west}]
      \fill[gray!15] (axis cs:0.0870,-2.6) rectangle (axis cs:0.2672,3.2);
      \draw[thin, gray] (axis cs:0.05,0) -- (axis cs:0.35,0);
      \addplot[thick, black]
        {5.1084068*(-0.3*x^2/0.0625) + 4.669403e-3/(1.21e-4+x^2)
         + 1.309029e-2/(8.281e-3+x^2)};
      \addlegendentry{$c_1^p$}
      \addplot[thick, black, dashed]
        {5.1084068*(-0.0807+0.383*x^2/0.0625) + 1.245174e-2/(1.21e-4+x^2)
         - 3.189562e-2/(8.281e-3+x^2)};
      \addlegendentry{$c_1^n$}
      \node[font=\small] at (axis cs:0.108,2.75) {(b)};
    \end{axis}
  \end{tikzpicture}
\caption{(a)~True nuclear-recoil spectrum of the IRIS benchmark
on natural xenon at the fitted normalization, before detector
selection. The dashed line marks the reconstructed LZ candidate
energy of $248\,\keV$ and the band its $\pm23\,\keV$ statistical
uncertainty~\cite{LZExtended2026}. After detector response and
selection, about seven signal events have true energy below
$120\,\keV$ and one lies above.  (b)~Proton and neutron couplings
$c_1^p$ (solid) and $c_1^n$ (dashed) of Eq.~\eqref{eq:c1-benchmark}.
The two couplings pass through zero at nearby momentum transfers,
suppressing the recoil rate between the two lobes in panel~(a).
The band spans the momentum transfers accessible to $^{131}$Xe at
$v_{\rm esc}+v_{\rm lab}$.}
  \label{fig:benchmark}
\end{figure}
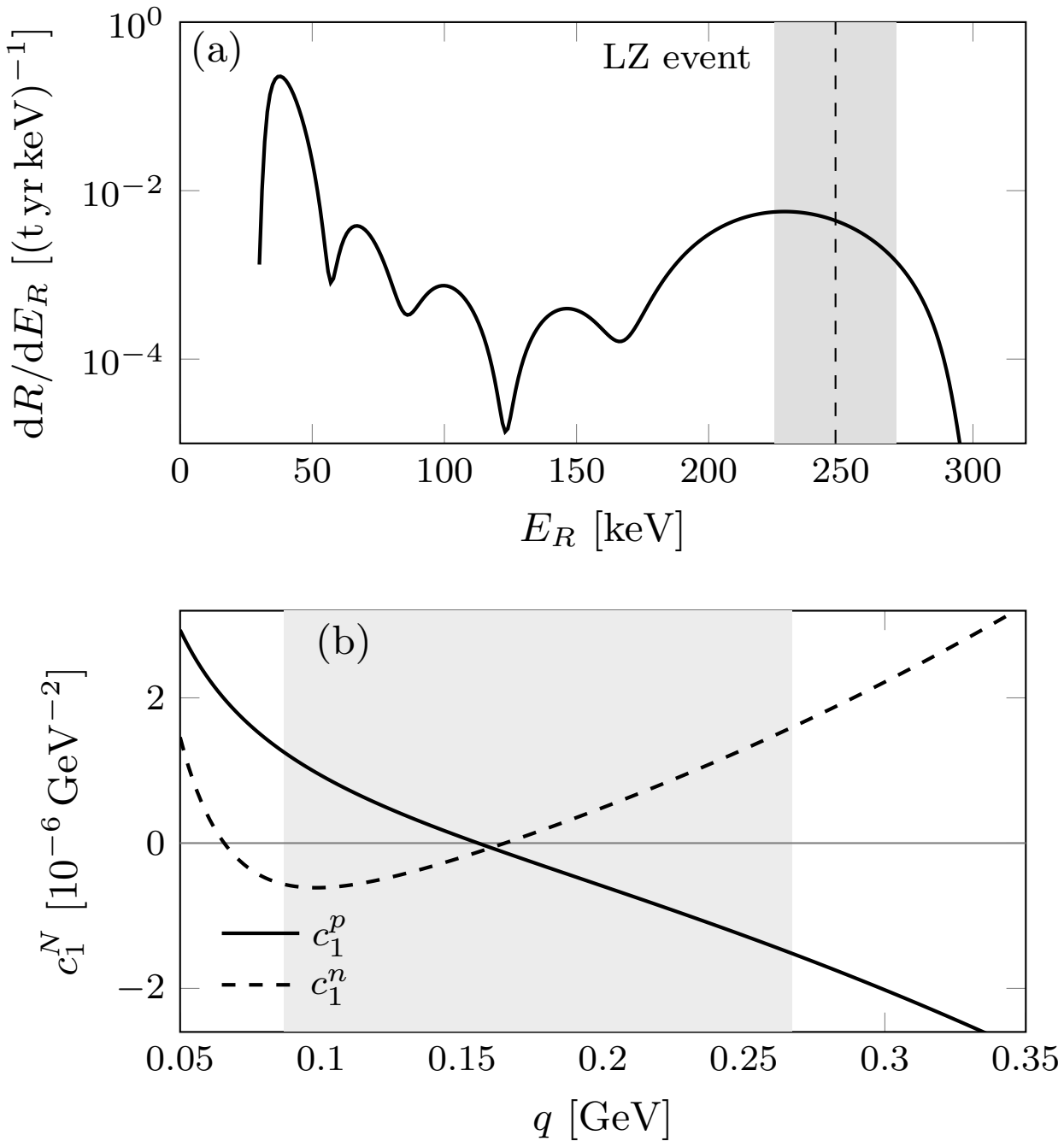

We take as the IRIS benchmark the parameter point in proposal C311 that gave the largest $q_0$ among the approximately $3.5\times10^5$ points evaluated under the reference background model
(Appendix~\ref{sec:agent}). At this point the incoming Dirac state has mass $m_\chi=156\,\GeV$ and scatters into a state heavier by $\delta=169.95\,\keV$, or $0.726\,\delta_{\max}$ at this mass [Eq.~\eqref{eq:deltamax}]. Its amplitude is $\amp_N=F_{SS}^N(t)\,\basisamp_{SS}^{(1/2)}$ with the coefficient of Eq.~\eqref{eq:F-ss-example}: a contact polynomial of first degree in $x$ and two scalar poles with $m_1=11\,\MeV$ and $m_2=91\,\MeV$. Table~\ref{tab:benchmark} lists the parameters at the fitted normalization, $\alpha=510.8$ in Eq.~\eqref{eq:alpha}. The couplings of the benchmark to protons and neutrons (Sec.~\ref{sec:observables}) are
\begin{equation}
  c_1^N(q^2)=\alpha\Bigl[C\,P_{SS}^N(x)
  +\sum_{k=1,2}\frac{g_{\chi,k}^S\,g_{N,k}^S}{m_k^2+q^2}\Bigr],
  \label{eq:c1-benchmark}
\end{equation}
with $x=q^2/\Lambda_{\rm ref}^2$, and are shown in Fig.~\ref{fig:benchmark}(b).

\begin{table}[tbp]
  \caption{Parameters of the IRIS benchmark at the fitted normalization $\alpha$ of
  Eq.~\eqref{eq:alpha}. The contact terms $\alpha CP_{SS}^N$ are in units
  of $10^{-6}\,\GeV^{-2}$, with $x=q^2/\Lambda_{\rm ref}^2$ and
  $C=10^{-8}\,\GeV^{-2}$. For each pole only the product of the two vertex
  couplings is determined.}
  \label{tab:benchmark}
  \begin{ruledtabular}
    \begin{tabular}{ll}
      Quantity & Value \\
      \colrule
      Dark-matter spin & $1/2$ (Dirac) \\
      Mass $m_\chi$ & $156\,\GeV$ \\
      Splitting $\delta$ & $+169.95\,\keV=0.726\,\delta_{\max}$ \\
      Contact, proton & $\alpha CP_{SS}^p=-1.53\,x$ \\
      Contact, neutron & $\alpha CP_{SS}^n=-0.412+1.96\,x$ \\
      Pole $m_1=11\,\MeV$ & $\alpha g_{\chi,1}^S g_{p,1}^S=4.67\times10^{-9}$ \\
        & $\alpha g_{\chi,1}^S g_{n,1}^S=1.25\times10^{-8}$ \\
      Pole $m_2=91\,\MeV$ & $\alpha g_{\chi,2}^S g_{p,2}^S=1.31\times10^{-8}$ \\
        & $\alpha g_{\chi,2}^S g_{n,2}^S=-3.19\times10^{-8}$ \\
      Normalization & $\alpha=510.8$ \\
      Selected signal events & $S=7.93$ \\
      Test statistic & $q_0=14.48$ (measured $L_z$ prior)
    \end{tabular}
  \end{ruledtabular}
\end{table}

The two couplings depend differently on the momentum transfer. For protons, both pole terms are positive, and the contact term, which is negative and grows as $q^2$, cancels their sum at $q=0.156\,\GeV$ ($E_R\simeq99\,\keV$ in $^{131}$Xe). For neutrons the $91\,\MeV$ pole term
is negative, and $c_1^n$ vanishes at $q=0.165\,\GeV$ ($112\,\keV$). The pole terms are larger at the low-energy maximum and the contact term at the candidate energy (Table~\ref{tab:uv-terms}). Their interference reduces the integrated xenon rate in both lobes (Appendix~\ref{app:uv-eff}). Over most of the kinematically allowed range the two couplings have opposite signs, so that protons and neutrons interfere destructively.

Figure~\ref{fig:benchmark}(a) shows the recoil spectrum at the mean detector speed. Endothermic kinematics confine the recoils to about 30--$300\,\keV$. In $^{131}$Xe the scattering requires speeds above $\sqrt{2\delta/\mu_T}=668\,\mathrm{km/s}$, close to $v_{\max}=776\,\mathrm{km/s}$. The minimum of $v_{\min}$ lies near $95\,\keV$, where the halo
supplies the largest flux integral. The nearby zeros of $c_1^p$ and $c_1^n$, close to the first minimum of the xenon form factor at $q\simeq0.15\,\GeV$, suppress the rate in this region. The spectrum has two lobes: a low-energy lobe at 30--$55\,\keV$, with a
sharp maximum at $38\,\keV$, and a high-energy lobe at 200--$260\,\keV$, with its maximum near $230\,\keV$, which contains the reconstructed energy of the LZ event. In $^{131}$Xe the low-energy maximum corresponds to $q\simeq0.096\,\GeV$ and the LZ event to $q\simeq0.246\,\GeV$, on opposite sides of the zeros in Fig.~\ref{fig:benchmark}(b). Of the $2.93$ recoils per tonne-year that the benchmark gives on natural xenon, $85\%$ lie in the low-energy lobe and $9.5\%$ in the high-energy lobe.

The low-energy lobe is suppressed by destructive proton--neutron interference. At its maximum, $c_1^n/c_1^p=-0.60$, close to the pointlike cancellation ratio $-Z/(A-Z)\simeq-0.70$ for $^{131}$Xe. The rate of the lobe is therefore sensitive to the neutron-to-proton ratio of the couplings. A change of this ratio by $2\%$ changes it by 16--19\%, and the rate of the
high-energy lobe by 3--4\%. At the benchmark mass and splitting the fit determines this ratio to within $-8\%$ and $+6\%$ ($\Delta q_0=1$; Appendix~\ref{app:recoil-inputs}). At the fitted normalization the largest partial wave of the amplitude is $1.6\times10^{-5}$, far below the unitarity bound of $1/2$ (Appendix~\ref{app:coefficients-checks}).

\subsection{Contributions of the two lobes}
\label{sec:origin}
The two lobes contribute unequally to the event count and to the fit. We
divide the spectrum at $E_R=120\,\keV$, between the lobes. After
detector response and selection, the low-energy lobe contributes $6.99$ of
the $7.93$ signal events and the high-energy lobe contributes $0.94$. The high-energy lobe contributes more strongly to the fit. We fit the two lobes with independent rates $r_{\rm low}$ and $r_{\rm high}$, defined relative to the benchmark, and also each lobe alone (Table~\ref{tab:overlap}). The high-energy
lobe alone gives $q_0=8.3$ and the low-energy lobe alone $6.2$. The high-energy lobe gains this from a single bin: in the bin that contains the $248\,\keV$ event (the event bin) one event is observed, where the expectation is $3\times10^{-4}$ for background only and $0.031$ with the benchmark.

\begin{table*}[t]
  \caption{Fits of the benchmark with independent rates $r_{\rm low}$ and
  $r_{\rm high}$ for its low- and high-energy lobes, relative to the
  benchmark fit, for three priors on $L_z$. The spectrum is divided at
  $120\,\keV$ with a smooth step of width $2\,\keV$. In the columns
  marked ``only'' one lobe is fitted with the other set to zero.
  $L_z^{(0)}$ is the value in the background-only fit. Rates are given
  with their 68\% intervals.}
  \label{tab:overlap}
  \begin{ruledtabular}
    \begin{tabular}{lcccccc}
      Prior on $L_z$ & $L_z^{(0)}$ & $q_0$, $r_{\rm low}=r_{\rm high}$ &
      $q_0$, high lobe only & $\hat r_{\rm high}$ &
      $q_0$, low lobe only & $\hat r_{\rm low}$ \\
      \colrule
      Measured & $-1.31$ & 14.48 & 8.27 & 1.03 $[0.31,2.45]$ &
        6.19 & 0.99 $[0.52,1.59]$ \\
      Width $\times2$ & $-2.32$ & 12.18 & 8.28 & 1.03 $[0.31,2.45]$ &
        3.89 & 0.98 $[0.47,1.60]$ \\
      Flat ($|L_z|\le4$) & $-3.06$ & 10.41 & 8.28 & 1.03 $[0.31,2.45]$ &
        2.13 & 0.95 $[0.29,1.61]$
    \end{tabular}
  \end{ruledtabular}
\end{table*}

The low-energy signal overlaps with the L-shell lines of $^{124}$Xe double electron capture~\cite{LZ2025Xe124DEC}, whose modeled charge yields depend on $L_z$ (Sec.~\ref{sec:data}). With the measured prior, the background-only fit prefers $L_z=-1.31$; adding the signal removes this pull. Relaxing the prior allows lower charge yields, so the background explains more of the low-energy events. The low-energy-only $q_0$ falls from $6.2$ to $3.9$ when the Gaussian standard deviation is doubled, and to $2.1$ with the flat prior. The high-energy-only $q_0$ remains $8.3$. The low-energy region thus drives the decrease in the full-model $q_0$ from $14.48$ to $10.41$ with the flat prior.

The low-energy lobe affects the gain in $q_0$ over the high-energy-only fit, the inferred splitting $\delta$ (Sec.~\ref{sec:ranges}), and the benchmark's ranking among the searched amplitudes. These results depend on a region where the recast gives weaker limits than LZ for the validation spectra (Sec.~\ref{sec:validation}).

The best amplitudes in the six other kinematic classes (Appendix~\ref{sec:overview}, Table~\ref{tab:classes}) fit the event bin comparably well but gain little elsewhere. They reach $q_0=8.8$--12.1 with the measured prior and 6.7--9.1 with the flat prior, compared with $14.48$ and $10.41$ for the benchmark.

\subsection{Significance}
\label{sec:significance}
For the full two-mediator benchmark spectrum, the measured $L_z$ prior gives $q_0^{\rm obs}=14.48$. None of the $1994$ successfully fitted background-only pseudo-experiments reaches this value. The corresponding one-sided 95\% upper bound on the local $p$ value is $1.50\times10^{-3}$, or $Z_{\rm loc}\ge2.97\sigma$ for this ensemble. Appendix~\ref{app:statistics} describes the six failed fits. Above $q_0=6$ the simulated tail is heavier than the asymptotic prediction, but this ensemble is too small to test the asymptotic estimate $\sqrt{q_0^{\rm obs}}=3.80\sigma$ at the observed threshold.

For the mass and splitting scan we apply the ranking and refitting procedure of Sec.~\ref{sec:calibration} to the data and to $1000$ background-only pseudo-experiments. With the measured prior, the largest refitted grid value in the data is $q_{0,\max}^{\rm obs}=12.67$ at $m_\chi=183\,\GeV$ and $\delta=175\,\keV$. Two pseudo-experiments reach or exceed this value, giving $p=0.002$ or $2.88\sigma$ ($68\%$ interval, $2.60$--$3.19\sigma$). With the flat prior, the fixed benchmark gives $q_0^{\rm obs}=10.41$ and the grid gives $q_{0,\max}^{\rm obs}=9.28$. Seven of $1000$ pseudo-experiments reach or exceed the latter value, giving $2.46\sigma$ ($2.30$--$2.62\sigma$). The change comes primarily from the low-energy lobe (Sec.~\ref{sec:origin}).

\begin{table}[t]
  \caption{Significance of the full two-mediator recoil spectrum for
two treatments of the charge-yield parameter $L_z$ in the $^{124}$Xe background model.
  At the fixed benchmark, the first row gives the asymptotic estimate
  and the second gives the local significance from background-only
  pseudo-experiments. The one-sided 95\% local lower bound for the
  measured prior uses the 1994 of 2000 fits that converged. The last
  two rows account for the scan over $m_\chi$ and
  $\delta$ at fixed interaction structure. They differ in whether the
  maximum $q_0$ after refitting includes the benchmark point previously
  optimized on the data. We quote the grid-only result in the last row.}
  \label{tab:significance}
  \begin{ruledtabular}
    \begin{tabular}{lcc}
      & Measured $L_z$ & Flat $L_z$ \\
      \colrule
      Asymptotic $\sqrt{q_0}$ & $3.80\sigma$ & $3.23\sigma$ \\
      Local (fixed amplitude) & $\geq 2.97\sigma$ & $2.88\sigma$ \\
      Global, benchmark included & $3.09\sigma$ & $2.58\sigma$ \\
      Global, grid only & $2.88\sigma$ & $2.46\sigma$
    \end{tabular}
  \end{ruledtabular}
\end{table}
The global values account for the freedom in $m_\chi$ and $\delta$. They do not account for the search over interaction structures that selected the benchmark (Appendix~\ref{sec:agent}).

\subsection{Allowed parameter ranges}
\label{sec:ranges}
\begin{figure*}[t]
  \centering
  \includegraphics[width=0.82\textwidth]{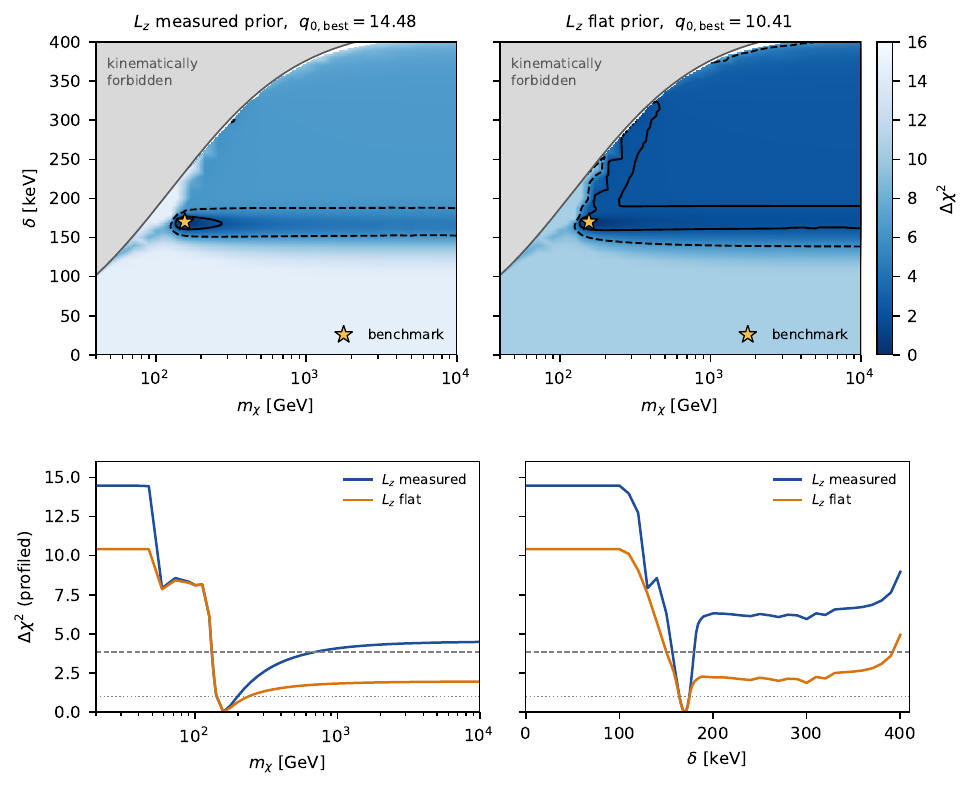}
  \caption{Profile-likelihood scan in $(m_\chi,\delta)$. Top:
  $\Delta\chi^2$ for the measured (left) and flat (right) priors on $L_z$,
  with the 68\% (solid) and 95\% (dashed) regions; gray is kinematically
  forbidden and the star marks the benchmark. Bottom: profiles in $m_\chi$
  and $\delta$ for both priors, with $\Delta\chi^2=1$ and 3.84 marked.}
  \label{fig:scan}
\end{figure*}

We scan $m_\chi$ and $\delta$ with the interaction structure of the benchmark fixed, as for the grid $\Omega$, and with the normalization profiled. Figure~\ref{fig:scan} shows $\Delta\chi^2$ of Eq.~\eqref{eq:dchi2}, and Table~\ref{tab:ranges} gives the intervals (Appendix~\ref{app:scans}).

\begin{table}[tbp]
  \caption{Allowed ranges from the one-dimensional profiles, with the
  other parameter profiled. The intervals for $S$ and $\alpha$ are evaluated
  at the best scan point. There the contact coefficients and pole coupling
  products in Table~\ref{tab:benchmark} scale with $\alpha$, and the signal
  yield scales with $\alpha^2$.}
  \label{tab:ranges}
  \begin{ruledtabular}
    \begin{tabular}{lcc}
      & Measured $L_z$ & Flat $L_z$ \\
      \colrule
      Best scan point & $157\,\GeV$, $170\,\keV$ & $157\,\GeV$, $170\,\keV$ \\
      $m_\chi$, 68\% & 141--$199\,\GeV$ & 141--$238\,\GeV$ \\
      $m_\chi$, 95\% & 131--$698\,\GeV$ & $\ge131\,\GeV$ \\
      $\delta$, 68\% & 164.2--$174.6\,\keV$ & 164.0--$175.0\,\keV$ \\
      $\delta$, 95\% & 156.5--$179.7\,\keV$ & 150--$392\,\keV$ \\
      $S$, 68\% & 4.6--12.1 & 3.7--12.2 \\
      $S$, 95\% & 2.2--17.0 & 1.0--17.2 \\
      $\alpha$, best scan point & 498 & 490 \\
      $\alpha$, 68\% & 381--617 & 341--619 \\
      $\alpha$, 95\% & 261--731 & 180--737
    \end{tabular}
  \end{ruledtabular}
\end{table}

The best scan point, $(157\,\GeV,170\,\keV)$, lies close to the benchmark. The two lobes constrain different parameters. The low-energy lobe constrains the splitting to $\delta=164$--$175\,\keV$ at $68\%$ for both priors. At $95\%$, the interval remains narrow with the measured prior but extends to $392\,\keV$ with the flat prior. With the reference halo and the benchmark coupling ratios and pole masses, the full-spectrum fit gives a $95\%$ profile lower bound of $131\,\GeV$ on $m_\chi$ for both priors. Whether a lighter particle can produce a $248\,\keV$ recoil depends on the splitting: for $m_\chi=120\,\GeV$, lowering $\delta$ from 170 to $130\,\keV$ raises the $^{136}$Xe recoil endpoint from about 200 to $260\,\keV$. The upper bound on $m_\chi$ is weak. The spectral shape depends on $m_\chi$ only through the reduced mass $\mu_T$, which saturates for $m_\chi\gg m_T$. With the measured prior, the profile exceeds the $95\%$ threshold by at most $0.6$ over the scan up to $10\,\TeV$.

The two poles play different roles. Over the benchmark momentum range, $q=0.09$--$0.27\,\GeV$, the propagator of the $11\,\MeV$ scalar differs from the massless propagator by at most $1.6\%$. The first pole therefore acts as a long-range exchange, and the data do not distinguish $m_1=11\,\MeV$ from a lighter scalar.

The second pole has a mass, $m_2=91\,\MeV$, comparable to the momentum transfer. At the benchmark mass and splitting with the measured $L_z$ prior, removing this pole worsens the fit by $\Delta\chi^2=12.4$ after refitting the overall yield and nuisance parameters, while keeping the contact coefficients and first-pole couplings in their benchmark ratios. Among nine mass and splitting points tested along the line of best splittings in Figure~\ref{fig:scan}, the largest $q_0$ without the second pole is 7.24, compared with $14.48$ for the benchmark. The second-pole mass is only weakly constrained. Scanning $m_2$, $m_\chi$ and $\delta$ while profiling the second-pole strength (Appendix~\ref{app:mediator}, Fig.~\ref{fig:mediator}) gives $m_2=70$--$142\,\MeV$ at $68\%$; at $95\%$, all tested masses from $15\,\MeV$ to $1\,\GeV$ are allowed. Profiling $m_2$ and its strength leaves the lower bound on $m_\chi$ unchanged. With the measured $L_z$ prior, the $68\%$ endpoints in $\delta$ shift by about $1\,\keV$, and the upper $95\%$ endpoint rises from 180 to $193\,\keV$. The lower scan edge, $146\,\keV$, remains allowed, so this scan does not determine the lower $95\%$ endpoint.

The ranges also depend on the halo model because only the fastest particles can scatter. As the escape speed increases from 498 to $608\,\mathrm{km/s}$~\cite{Smith2007RAVE}, the best-fit point shifts from $(179\,\GeV,160\,\keV)$ to $(130\,\GeV,184\,\keV)$, while the maximum $q_0$ remains between 14.4 and 14.5. Across the halo models tested, the two lobes of the best-fit recoil spectrum remain at nearly the same energies despite the shifts in the preferred mass and splitting (Appendix~\ref{app:halo}).

\subsection{Predictions and experimental tests}\label{sec:predictions}

\emph{The low-energy lobe in xenon.} At the fitted normalization, the benchmark predicts about $2.5$ nuclear recoils per tonne-year in natural xenon between $30$ and $55\,\keV$, with its maximum near $38\,\keV$. Allowing the two lobes independent normalizations gives a $68\%$ profile interval of 1.3--4.0 recoils per tonne-year in this window, based on $r_{\rm low}$ with the measured prior (Table~\ref{tab:overlap}). Independent XENON1T data cover this energy range; its extended nuclear-recoil search reached $54.4\,\keV$~\cite{XENON1TEFT2024}. With the public approximate likelihood of the one-tonne-year WIMP search~\cite{XENON1T2018,XENON1TLikelihood2022}, the benchmark predicts 1.6 selected events and lowers $-2\ln L$ by 1.1 relative to background alone, so these data neither exclude nor confirm the lobe.

In the LZ sample fitted here, the low-energy lobe contributes 7.0 selected events, between the upper limits that LZ published for $\mathcal O_1$ spectra with $\delta=50$ and $150\,\keV$, which correspond to 3.6--5.4 and 8.3--8.6 selected events~\cite{LZExtendedHEPData} (Appendix~\ref{app:detector-validation}). For the 2024 LZ WIMP search~\cite{LZWS2024}, folding the benchmark spectrum with the published WS2024 efficiency gives 7.7 selected events in $3.3\,\mathrm{t\,yr}$, recorded in the same 220 live days as the sample fitted here, and an estimated 9.8 events in the combined $4.2\,\mathrm{t\,yr}$ exposure. The published limit for a $156\,\GeV$ elastic WIMP corresponds to about 2.3 selected events, but it is set by recoils below $30\,\keV$, where the benchmark has no rate. Existing data thus reach the predicted rate, but no published analysis tests the lobe; that requires a fit with the benchmark spectrum.

XENONnT and PandaX-4T provide independent xenon samples~\cite{XENONnT2025,PandaX2024}. The XENONnT inelastic search~\cite{XENONnTInelastic2026} assumes a spin-independent spectrum with a Helm form factor, which the momentum-dependent couplings of the benchmark do not follow, so its limits do not apply directly.

\emph{Above the LZ window.} For the reference halo at the mean detector speed, the benchmark spectrum ends at $300\,\keV$ on $^{136}$Xe, with only $1.2\%$ of the rate above $260\,\keV$. Keeping the particle parameters fixed, a seasonal change of $\pm15\,\mathrm{km/s}$ in detector speed moves the endpoint from about $278\,\keV$ in December to $322\,\keV$ in June. Refitting $m_\chi$ and $\delta$ for each halo model in Appendix~\ref{app:halo} gives endpoints of 289--$306\,\keV$ at the respective mean detector speeds. The thermal higgsino of Ref.~\cite{FanReece2026Higgsino} produces no recoils below $60\,\keV$ for the splittings considered here. At $\delta=350\,\keV$, it predicts $1.59$ recoils per tonne-year between $270$ and $590\,\keV$, compared with $0.090$ between $215$ and $270\,\keV$ (Appendix~\ref{sec:comparison}). Measurements at both ends of the spectrum can therefore distinguish the two interpretations.

\emph{Other targets.} The endothermic transition is kinematically forbidden on light nuclei. Equation~\eqref{eq:deltamax} gives $\delta_{\max}=101\,\keV$ for argon, ranging from $92$ to $114\,\keV$ across the halo variations. These values lie well below $\delta=170\,\keV$, so the benchmark predicts no argon signal. Scattering remains allowed on iodine ($\delta_{\max}=225\,\keV$), cesium ($231\,\keV$) and tungsten ($274\,\keV$). PICO iodine data constrain spin-independent inelastic scattering with splittings near $170\,\keV$~\cite{Bramante2016InelasticFrontier}; for the benchmark they must be evaluated with its momentum-dependent couplings. For the benchmark mass and reference halo, $\delta_{\max}$ ranges from $154$ to $163\,\keV$ across germanium isotopes, making the $\delta=170\,\keV$ transition inaccessible on all of them. Scattering can become allowed at nearby masses and smaller splittings.

\emph{Annual modulation.} Only particles with speeds above $668\,\mathrm{km/s}$ can scatter on $^{131}$Xe, making the rate strongly sensitive to the detector speed, which varies by about $\pm15\,\mathrm{km/s}$ over the year~\cite{TuckerSmithWeiner2001,LewinSmith1996}. From December to June, the low-energy rate rises by a factor of $6.9$ and the high-energy rate by a factor of $5.0$. The corresponding modulation amplitudes, $75\%$ and $66\%$, greatly exceed the few percent expected for elastic scattering, making candidate-event arrival times a further test.

\subsection{Constraints on Lagrangian realizations}\label{sec:requirements}
The recoil fit determines the contact coefficients and the products of the dark and nucleon couplings at each pole (Table~\ref{tab:uv-coeff}). A microscopic model must reproduce both the contact term's momentum dependence and the proton-to-neutron coupling ratios of $0.38$ and $-0.41$. A single heavy scalar exchange cannot reproduce the contact coefficients, while a pure Higgs portal gives nearly equal proton and neutron couplings. A realization involving only up- and down-quark scalar densities requires couplings of opposite sign to reproduce the fitted ratios (Appendix~\ref{app:uv-quarks}).

The $11\,\MeV$ scalar is the most constrained. For equal proton and neutron couplings and perturbative dark couplings, supernova cooling requires a nucleon coupling above the trapping boundary near $8\times10^{-5}$~\cite{Joseph2026SNScalars}, whereas an extrapolated LSND estimate allows only couplings below $(2$--$6)\times10^{-5}$ (Appendix~\ref{app:uv-constraints}). The two bounds conflict by a factor of 1.3--4, comparable to their uncertainties; both must be recomputed for the fitted coupling ratio and as a function of $m_1$, which the fit does not fix (Sec.~\ref{sec:ranges}).

Diagonal couplings or a local population of the heavier state would produce additional elastic or exothermic recoils, respectively. The recast limits a common ratio of diagonal to transition couplings to $|\kappa|<1.6\times10^{-4}$ and the local fraction of the heavier state to $f_{\rm exc}<7\times10^{-5}$ (Appendix~\ref{app:uv}).

\section{Conclusions}\label{sec:conclusions}

We have presented IRIS, a dark matter model for the $248\,\keV$ LZ candidate in which a Dirac particle scatters into a heavier state. At the best-fitting point found in the amplitude search, our IRIS benchmark ($m_\chi=156\,\GeV$, $\delta\simeq170\,\keV$), interference between a scalar contact term and scalar poles at $11$ and $91\,\MeV$ produces two lobes in the xenon recoil spectrum. The high-energy lobe covers the candidate energy, while the low-energy lobe, with its maximum near $38\,\keV$, carries most of the rate. Removing the Gaussian constraint on $L_z$ in the $^{124}$Xe background model lowers the low-energy-only $q_0$ from $6.2$ to $2.1$, while the high-energy-only value remains 8.3. The mass and splitting scan gives a significance of $2.9\sigma$ with the measured charge-yield constraint and $2.5\sigma$ with the flat prior. At the benchmark mass and splitting, removing the second scalar exchange worsens the fit by $\Delta\chi^2=12.4$ with the other coupling ratios fixed. Its mass, however, is only weakly constrained once its coupling strength is profiled.

With the benchmark interaction fixed and the signal yield profiled, the reference halo and the measured charge-yield prior give the one-dimensional $68\%$ intervals $m_\chi=141$--$199\,\GeV$ and $\delta=164.2$--$174.6\,\keV$ (Table~\ref{tab:ranges}). The $95\%$ profile lower bound on $m_\chi$ is $131\,\GeV$ for both charge-yield priors. Across the tested halos, the recoil spectrum is more stable than the inferred particle parameters. Increasing the escape speed from $498$ to $608\,\mathrm{km/s}$ shifts the best fit from $(179\,\GeV,160\,\keV)$ to $(130\,\GeV,184\,\keV)$. After refitting with the measured charge-yield prior, however, the maximum of the low-energy lobe remains at 37--$38\,\keV$, and the true recoil rate between $30$ and $55\,\keV$ ranges from $2.45$ to $2.58$ recoils per tonne-year across all halo choices in Table~\ref{tab:halo}.

Existing xenon data can test the low-energy prediction. The IRIS benchmark predicts about $2.5$ nuclear recoils per tonne-year between $30$ and $55\,\keV$, within the standard WIMP-search regions of LZ, XENONnT and PandaX-4T. For the reference halo, the low-energy rate in June is about seven times that in December. At the mean detector speed, the xenon spectrum ends near $300\,\keV$, whereas the higgsino spectrum extends to higher energies. The IRIS transition is kinematically forbidden on argon. Applying the standard LZ WIMP-search likelihood to the benchmark spectrum would test its low-energy rate, while an independent measurement of charge yields from $^{124}$Xe double electron capture involving the L shell would constrain the background in the same region. A microscopic realization must reproduce the momentum-dependent contact term and the two distinct proton-to-neutron coupling ratios while suppressing elastic and exothermic scattering. For the lighter mediator, supernova cooling and beam-dump bounds must be evaluated together at the fitted coupling ratio (Sec.~\ref{sec:requirements}, Appendix~\ref{app:uv}).

\section*{Data and code availability}
The LZ data analyzed in this work are publicly available from
HEPData~\cite{LZExtendedHEPData}. Table~\ref{tab:benchmark} specifies
the IRIS benchmark amplitude. The analysis code is available at \url{https://github.com/wsunamoutlook-prog/dm_discovery}.

\begin{acknowledgments}
We acknowledge useful conversations with Cooper Niu. W.S. acknowledges support from Moduli Science Limited.
\end{acknowledgments}

\appendix

\section{Amplitude conventions and derivations}
\label{app:amplitudes}

\emph{Relation to Lagrangians.} Lagrangians related by an invertible
local field redefinition give the same on-shell scattering amplitudes
when all induced terms are kept to the order of the calculation~\cite{Criado2019FieldRedefinitions}.
For fixed external states at generic kinematics, the independent spin
structures in Eq.~\eqref{eq:nucleon-amplitude} let us compare such
descriptions through the same coefficient functions
$F_a^p(s,t)$ and $F_a^n(s,t)$~\cite{Ma2023OnShellEFT,DelNobile2018Dictionary}.
The recoil spectrum depends on each scalar pole only through its mass and
the products of its dark and nucleon couplings [Eq.~\eqref{eq:uv-F}].
Rescaling a dark coupling and inversely rescaling both nucleon couplings
leaves the tree-level recoil spectrum unchanged, but not the decays of the
mediator or the bounds on it (Appendix~\ref{app:uv-constraints}). Recoil
data therefore determine the pole residues, not the individual vertex
couplings.

Working with amplitudes also lets us test how contact and exchange terms interfere
over the measured momentum range before choosing a microscopic origin for
either term. We restrict the search to the contact polynomials and scalar
exchanges of Sec.~\ref{sec:consistency}, with the tree-level checks in
Appendix~\ref{app:coefficients-checks}.
Predicting mediator lifetimes or the relic abundance requires additional
interactions and individual couplings, as illustrated by the Lagrangian
realizations in Appendix~\ref{app:uv}.

\emph{Bases for spin zero and spin one.} Section~\ref{sec:setup} gives the
Dirac basis. The bases for scalar and vector dark matter use the same
nucleon bilinears $B_b^N$.

\emph{Complex scalar (\(j_\chi = 0\)).} A scalar dark particle carries no polarization
index. The single label $a=b$ therefore specifies the covariant,
\begin{equation}
  \basisamp_b^{(0)} = M_+ B_b^N,
  \qquad b\in\mathcal B .
\end{equation}
The factor $M_+$ fixes our normalization.

\emph{Massive complex vector (\(j_\chi = 1\)).} Let $\varepsilon$ and $\varepsilon'$ denote the
incoming and outgoing dark-vector polarizations, with
$p\cdot\varepsilon=p'\cdot\varepsilon'=0$. To resolve their three
physical components, we introduce the dimensionless four-vectors
\begin{align}
  e_1^\mu &= (k+k')^\mu/\Lambda_{\rm ref}, \\
  e_2^\mu &= q^\mu/\Lambda_{\rm ref}, \\
  e_3^\mu &= \epsilon^{\mu\nu\rho\sigma}
               p_\nu k_\rho p'_\sigma/\Lambda_{\rm ref}^3 ,
\end{align}
where $\epsilon^{\mu\nu\rho\sigma}$ is the Levi-Civita tensor with
$\epsilon^{0123}=+1$ and
$\Lambda_{\rm ref}=0.25\,\GeV$ fixes the normalization.
At generic noncollinear kinematics these vectors span each
physical polarization space after transverse projection.
Define the nine polarization products
\begin{equation}
  D_{ij}=(\varepsilon'^{*}\!\cdot e_i)
         (\varepsilon\!\cdot e_j),
  \qquad i,j\in\{1,2,3\}.
\end{equation}
Under the interchange of the initial and final states,
$(p,k)\leftrightarrow(p',k')$, the vectors transform as
$e_i\to\eta_ie_i$ with $(\eta_1,\eta_2,\eta_3)=(1,-1,-1)$; for $e_3$
this follows from momentum conservation. We use combinations that are
Hermitian under this interchange. They are $H_{ii}=D_{ii}$ and, for
$i<j$,
\begin{align}
  H_{ij}&=(D_{ij}+\eta_i\eta_jD_{ji})/\sqrt{2},\\
  H_{ji}&=(D_{ij}-\eta_i\eta_jD_{ji})/(i\sqrt{2}).
\end{align}
The full index is the ordered triple $a=(i,j,b)$, with
\begin{equation}
  \basisamp_{ijb}^{(1)} = M_+ H_{ij} B_b^N,
  \qquad i,j\in\{1,2,3\},\quad b\in\mathcal B .
\end{equation}

\emph{Nonrelativistic operators.} Table~\ref{tab:operators} lists the
standard operators in Eq.~\eqref{eq:nr-matching}. Additional rank-two
structures used for vector dark matter are described in
Appendix~\ref{app:recoil-inputs}. Here $\bm S_\chi$ and $\bm S_N$ act
on the dark-matter and nucleon spin states. The operator
$\mathcal O_2=(\bm v^\perp)^2$ and terms of higher order in $\bm v^\perp$
are not used.

\begin{table*}[t]
  \caption{Standard nonrelativistic operators in Eq.~\eqref{eq:nr-matching}, with
  $\bm q$ pointing into the target. Relative to
  Refs.~\cite{Fitzpatrick2013EFT,Anand2014Responses}, the operators odd in
  $\bm q$, $\mathcal O_{3,5,9,10,11,13,14}$, change sign.}
  \label{tab:operators}
  \begin{ruledtabular}
    \begin{tabular}{ll}
      $\mathcal O_1=\mathbf{1}$ &
      $\mathcal O_9=i\bm S_\chi\cdot(\bm S_N\times\bm q/m_N)$ \\
      $\mathcal O_3=i\bm S_N\cdot(\bm q/m_N\times\bm v^\perp)$ &
      $\mathcal O_{10}=i\bm S_N\cdot\bm q/m_N$ \\
      $\mathcal O_4=\bm S_\chi\cdot\bm S_N$ &
      $\mathcal O_{11}=i\bm S_\chi\cdot\bm q/m_N$ \\
      $\mathcal O_5=i\bm S_\chi\cdot(\bm q/m_N\times\bm v^\perp)$ &
      $\mathcal O_{12}=\bm S_\chi\cdot(\bm S_N\times\bm v^\perp)$ \\
      $\mathcal O_6=(\bm S_\chi\cdot\bm q/m_N)(\bm S_N\cdot\bm q/m_N)$ &
      $\mathcal O_{13}=i(\bm S_\chi\cdot\bm v^\perp)(\bm S_N\cdot\bm q/m_N)$ \\
      $\mathcal O_7=\bm S_N\cdot\bm v^\perp$ &
      $\mathcal O_{14}=i(\bm S_\chi\cdot\bm q/m_N)(\bm S_N\cdot\bm v^\perp)$ \\
      $\mathcal O_8=\bm S_\chi\cdot\bm v^\perp$ &
      $\mathcal O_{15}=-(\bm S_\chi\cdot\bm q/m_N)\,
        [(\bm S_N\times\bm v^\perp)\cdot\bm q/m_N]$
    \end{tabular}
  \end{ruledtabular}
\end{table*}

\emph{Inelastic kinematics.} Operators with explicit velocity dependence
use the inelastic transverse relative
velocity~\cite{Barello2014Inelastic}
\begin{equation}
  \bm v^\perp_{\rm inel}=\bm v-\frac{\bm q}{2\mu_N}-\frac{\delta}{q^2}\,\bm q,
  \qquad \bm v^\perp_{\rm inel}\cdot\bm q=0,
  \label{eq:vperp-inel}
\end{equation}
where $\bm q$ points into the target and $\mu_N$ is the dark
matter--nucleon reduced mass. With $\xi_N\equiv\delta m_N/q^2$,
expressing the matched amplitude in terms of $\bm v^\perp_{\rm inel}$
changes four coefficients,
\begin{align}
  c_6^N&\to c_6^N+i\xi_N\,(c_{13}^N+c_{14}^N), &
  c_9^N&\to c_9^N-i\xi_N\,c_{12}^N, \nonumber\\
  c_{10}^N&\to c_{10}^N-i\xi_N\,c_7^N, &
  c_{11}^N&\to c_{11}^N-i\xi_N\,c_8^N,
  \label{eq:inelastic-shifts}
\end{align}
and leaves the others unchanged. The extra term $-\delta\,\bm q/q^2$ in
$\bm v^\perp_{\rm inel}$ drops out of $\mathcal O_3$, $\mathcal O_5$ and
$\mathcal O_{15}$, which contain $\bm v^\perp$ only through
$\bm q\times\bm v^\perp$ or $(\bm S_N\times\bm v^\perp)\cdot\bm q$.

\emph{Contact structures for spin zero.} For scalar dark matter the
structures $\mathcal T_\ell$ of Eq.~\eqref{eq:contact} are the four basis
covariants $\basisamp_b^{(0)}$ and the three structures
\begin{align}
  &\frac{\bar u_N'\gamma_\mu u_N\,w^\mu}{\Lambda_{\rm ref}^2},\qquad
   \frac{\bar u_N'\gamma_\mu\gamma_5u_N\,w^\mu}{\Lambda_{\rm ref}^2},
   \nonumber\\
  &\frac{i\,\bar u_N'[\gamma_\mu,\gamma_\nu]u_N\,p_+^\mu w^\nu}
        {2\Lambda_{\rm ref}^3},
  \label{eq:scalar-structures}
\end{align}
where $\bar u_N'\equiv\bar u_N(k')$, $u_N\equiv u_N(k)$, $p_+\equiv p+p'$ and $w^\mu\equiv i\epsilon^{\mu\nu\rho\sigma}p_{+\nu}(k+k')_\rho q_\sigma$.
The Dirac equation reduces these three structures to the basis covariants,
with coefficients that are polynomials in $s$ and $t$.

\emph{Contact structures for spin one.} For vector dark matter the
structures are the basis covariants $\basisamp_{ijb}^{(1)}$ and the local
contractions of $\varepsilon'^*$, $\varepsilon$, a nucleon bilinear
$\bar u_N'\Gamma u_N$ with
$\Gamma\in\{\mathbf{1},i\gamma_5,\gamma^\mu,\gamma^\mu\gamma_5,
\sigma^{\mu\nu}\}$, and up to three of the momenta $p_+$, $k+k'$ and $q$,
formed with the metric and the Levi-Civita tensor at nucleon-level
operator dimension at most eight. Each contraction is normalized by
$M_+/\Lambda_{\rm ref}^{n}$, with $n$ the number of momenta, and split into its Hermitian and anti-Hermitian parts. The following structures carry the normalizations shown instead: the products of $\basisamp_b^{(0)}$ with
\begin{align}
  I&=-\varepsilon'^*\!\cdot\varepsilon, \qquad
  Q=\frac{(\varepsilon'^*\!\cdot q)(\varepsilon\cdot q)}
         {\Lambda_{\rm ref}^2}, \nonumber\\
  E&=-\frac{\epsilon_{\mu\nu\rho\sigma}\varepsilon'^{*\mu}\varepsilon^\nu
           p_+^\rho q^\sigma}{M_+\Lambda_{\rm ref}},
  \label{eq:vector-factors}
\end{align}
and the contractions $M_+J_\mu\,\bar u_N'\Gamma^\mu u_N$, with
$\Gamma^\mu\in\{\gamma^\mu,\gamma^\mu\gamma_5\}$, of the currents
\begin{align}
  J_{\rm a}^\mu&=\frac{i\epsilon^{\mu\nu\rho\sigma}
      \varepsilon'^*_\nu\varepsilon_\rho p_{+\sigma}}{M_+},\nonumber\\
  J_{\rm t}^\mu&=\frac{i}{4\Lambda_{\rm ref}}\bigl[(\varepsilon'^*\!\cdot q)
      \,\varepsilon^\mu+\varepsilon'^{*\mu}(\varepsilon\cdot q)\bigr].
  \label{eq:vector-currents}
\end{align}
The expansion coefficients of these structures in the basis
$\basisamp_{ijb}^{(1)}$ are rational functions of $s$ and $t$. The
structure $I$ is the one that enters the pole terms of
Eq.~\eqref{eq:pole}.

\subsection{Coefficient functions, parameter ranges and consistency checks}
\label{app:coefficients-checks}

\emph{Contact structures.}
The reference scale \(\Lambda_{\rm ref}\) in \(x=-t/\Lambda_{\rm ref}^2\)
also normalizes the spin-one covariants. The polynomial expansion
\(P_\ell^N=\sum_{j\geq0}d_{\ell,j}^N x^j\)
was truncated at \(j=1\) in the search. An additional explicit
\(s\)-dependence would require matching to the motion of a bound
nucleon. The nuclear calculation used here treats polynomials in \(x\).
The spin structures can themselves depend on \(s\) and \(t\).
Expanding each \(\mathcal T_\ell\) in the covariant basis gives two
equivalent expressions for the contact amplitude,
\begin{equation}
  \amp_{N,{\rm c}}=C\sum_\ell P_\ell^N(x)\,\mathcal T_\ell
            =\sum_a F_{a,{\rm c}}^N\,\basisamp_a .
  \label{eq:F-contact}
\end{equation}
If \(\mathcal T_\ell\) is itself a basis covariant \(\basisamp_{a'}\),
then \([\mathcal T_\ell]_a=\delta_{aa'}\) in Eq.~\eqref{eq:contact}.
For other local contractions, \([\mathcal T_\ell]_a\) can contain kinematic
denominators where the basis loses rank. The local amplitude remains
regular there. We evaluate recoil rates directly from its spin matrix.

For Dirac dark matter, the local structures contract a dark bilinear and
a nucleon bilinear, each with a Dirac matrix drawn from
\(\{\mathbf{1},i\gamma_5,\gamma^\mu,\gamma^\mu\gamma_5,\sigma^{\mu\nu}\}\),
using the metric, the Levi-Civita tensor and at most two four-momenta drawn from \((p+p')^\mu\), \((k+k')^\mu\) and \(q^\mu\). The resulting local structures have
nucleon-level operator dimension at most eight before multiplication by
\(P_\ell^N(x)\). For example, the elastic axial--axial contraction
\((\bar u_\chi'\gamma^\mu\gamma_5u_\chi)
  (\bar u_N'\gamma_\mu\gamma_5u_N)\)
has six nonzero basis coefficients whose kinematic denominators cancel
in the amplitude. The contact structures for scalar and vector dark matter are given above.

\emph{Scalar-exchange vertices.}
For a single mediator, Eq.~\eqref{eq:pole} gives the exchange amplitude
\begin{equation*}
  \amp_{N,k}=\sum_a F_{a,k}^N\,\basisamp_a
            =\frac{G_k^\chi G_k^N}{m_k^2-t}.
\end{equation*}
The nucleon vertex is
\(G_k^N=g_{N,k}^S B_S^N+g_{N,k}^P B_P^N\). The dark vertex is
\begin{equation*}
G_k^\chi =
\begin{cases}
  \zeta_{\chi,k}, & j_\chi=0,\\
  g_{\chi,k}^S B_S^\chi+g_{\chi,k}^P B_P^\chi, & j_\chi=1/2,\\
  -\zeta_{\chi,k}\,\varepsilon'^*\!\cdot\varepsilon, & j_\chi=1 .
\end{cases}
\end{equation*}
All vertex couplings are real. The \(g\)'s are dimensionless and
\(\zeta_{\chi,k}\) has mass dimension one. For a Dirac particle,
\begin{equation}
  F_{rb,k}^N=\frac{g_{\chi,k}^r g_{N,k}^b}{m_k^2-t},
  \qquad r,b\in\{S,P\}.
  \label{eq:pole-fermion}
\end{equation}
The other twelve coefficients vanish for this exchange. For a complex
scalar, \(F_{b,k}^N=\zeta_{\chi,k}g_{N,k}^b/[M_+(m_k^2-t)]\) for
\(b\in\{S,P\}\). For a massive vector, expanding
\(I=-\varepsilon'^*\!\cdot\varepsilon\) in the \(H_{ij}\) introduces
kinematic coefficients. The fit determines the product of the two
vertex couplings. Constraints on the individual benchmark couplings
depend on the mediator model (Sec.~\ref{sec:requirements}).

\emph{Masses and kinematic domain.}
We take \(1\,\GeV\leq m_\chi\leq100\,\TeV\) and \(10\,\MeV\leq m_k\leq1\,\TeV\). Elastic scattering has \(\delta=0\).
The exothermic proposal range extends to \(-200\,\MeV\), subject to the
nonrelativistic cuts below. For an endothermic transition the exact upper endpoint of \(\delta\) is
the largest \(\sqrt{s_T}-m_\chi-m_T\) over xenon isotopes \(T\), evaluated
at \(v_{\max}\), where \(s_T=(p+p_T)^2\) and \(p_T\) is the initial nuclear
four-momentum. To leading nonrelativistic order it is \(\delta_{\max}\) of
Eq.~\eqref{eq:deltamax}. For other targets the same expression uses the
isotopes of that target. We require recoil support in the nuclear
response range \(1\)--\(700\,\keV\), \(|\delta|/m_\chi\leq10^{-3}\),
and an outgoing dark-matter speed below \(0.1c\). For exothermic
scattering the incoming-density assumption in Sec.~\ref{sec:consistency}
assigns the local density to the excited state. We treat that population
as an assumption about the halo and do not predict its relic abundance.

\emph{Hermiticity and partial-wave unitarity.}
We compare the spin matrix of the reverse transition with the
Hermitian conjugate of the forward matrix at interchanged momenta.
Separately for protons and neutrons, we form the helicity partial waves
\begin{equation}
  a^J_{fi}(s)=\frac{\sqrt{\beta_f\beta_i}}{32\pi}
    \int_{-1}^{1}\!\dd\cos\theta\,
    d^J_{h_ih_f}(\theta)\,\amp_{fi}(s,\theta),
  \label{eq:partial-wave}
\end{equation}
with \(\beta_c=2p_c/\sqrt{s}\), \(p_c\) the center-of-mass momentum in
channel \(c\), and \(h_{i,f}\) the initial and final helicity
differences. For distinct dark states the coupled matrix contains the
forward and reverse transitions with vanishing diagonal tree amplitudes.
For a single elastic species we use its elastic amplitude.
We bound the eigenvalues of each Hermitian tree-level partial-wave matrix
in magnitude by \(1/2\) at 21 energies from \(10\,\keV\) to \(0.5\,\GeV\)
above the higher threshold, and bound the remainder of the partial-wave series analytically.
This gives a necessary unitarity check on the tested channels and energies.
Let \(a_*\) be the largest absolute eigenvalue on this grid at the
reference normalization. Rescaling the amplitude by \(\alpha\) requires
\(\lvert\alpha\rvert a_*\leq 1/2\). For \(a_*>0\),
Eq.~\eqref{eq:alpha} then gives \(S\leq S_{\rm ref}/(4a_*^2)\).
We also impose \(S\leq100\) events.
For the benchmark at its fitted normalization \(\lvert\alpha\rvert a_*=1.6\times10^{-5}\), so that the 100-event cap is the tighter bound; the same holds for all points of the grid \(\Omega\) (Sec.~\ref{sec:calibration}).

\emph{Numerical validity and scope.}
We sum contact and exchange amplitudes before squaring. We record a
point as numerically unresolved if the estimated roundoff error exceeds
\(10^{-10}\) of the coherent sum in magnitude, or if the nuclear
matching or partial-wave expansion fails to converge. Kinematically
inaccessible and numerically unresolved points are omitted from scoring
and carry no experimental exclusion. These tests apply to the
nucleon-level interactions used for the nuclear-recoil calculation.
Constraints from electroweak gauge invariance, mediator production or relic abundance require additional assumptions about their ultraviolet
completion.

\subsection{Nonrelativistic matching, xenon responses and halo inputs}
\label{app:recoil-inputs}

\emph{Matching checks.} The ellipsis in Eq.~\eqref{eq:nr-matching} denotes terms
of higher order in $v$ and $q/m_N$, with $|\bm q|=\sqrt{-t}$ to the order
used in the matching. We count $\delta/m_\chi$ as
$\mathcal O(v^2)$ in the velocity expansion.
To check the matching we scale $\bm q$ and $\bm v$ by a common
factor and $\delta$ by its square. We compare the resulting leading spin
matrix with its operator expansion at independent kinematic points and
with known analytic limits~\cite{DelNobile2018Dictionary}. A cancellation between contributions can promote
terms that are subleading for each of them, so for the complete amplitude
we compare the leading-order and exact results again, at $q$ from 0.005 to $0.45\,\GeV$, and require agreement to $10\%$. For scalar and Dirac dark matter the one-body matching uses
$\mathcal O_1$ and $\mathcal O_3$--$\mathcal O_{15}$. For vector dark
matter we also retain the implemented rank-two dark-spin currents,
including the traceless spin quadrupole. We score an amplitude only if
its leading structures and their nuclear responses are implemented.
The two-mediator benchmark requires only $\mathcal O_1$.

\emph{Nuclear responses.} In Eq.~\eqref{eq:responses}, the kinematic factors
$R_X^{\tau\tau'}$ are bilinear in the isoscalar and isovector
combinations of $c_i^p$ and $c_i^n$ and at most linear
in $(v_T^\perp)^2$, the square of the transverse velocity of the
dark matter--nucleus system. The $W_{X,T}^{\tau\tau'}$ are the nuclear
responses $M$, $\Sigma'$, $\Sigma''$, $\Delta$, $\Phi''$ and
$\tilde\Phi'$, together with the interferences $M\Phi''$ and
$\Delta\Sigma'$. Interference between operators and between protons and
neutrons is retained. We compute the responses of $^{128,129,130,131,132,
134,136}$Xe from shell-model one-body density matrices obtained with the
GCN interaction and distributed with
\textsc{dmscatter}~\cite{Gorton2023dmscatter}, using the same densities for
all responses. For $^{124}$Xe and $^{126}$Xe, which together make up
$0.18\%$ of natural xenon, only the $M$ response is available, from a Helm
form factor~\cite{Helm1956,LewinSmith1996}. These isotopes have $J=0$, so
$\Phi''$ is the only other response they can have; an amplitude that needs
it while a $^{124}$Xe or $^{126}$Xe channel is open is not scored. The rates
of the isotopes are added with their natural abundances.

The squared amplitude $\overline{|\widehat\amp_T|^2}$ is at most linear in $(v_T^\perp)^2=v^2-v_{\min}^2$. The velocity integral in Eq.~\eqref{eq:rate}
therefore reduces to the two
moments $\int\dd^3v\,f_{\rm lab}/v$ and
$\int\dd^3v\,f_{\rm lab}\,(v^2-v_{\min}^2)/v$. For $\delta>0$ only speeds above $\sqrt{2\delta/\mu_T}$ contribute
(Sec.~\ref{sec:observables}), so that low recoil energies are suppressed
and a larger fraction of the events lies at high recoil energy than for
elastic scattering.

\emph{Halo inputs.} In Eq.~\eqref{eq:shm} we take the most
probable speed $v_0=220\,\mathrm{km/s}$, the escape speed
$v_{\rm esc}=544\,\mathrm{km/s}$~\cite{Smith2007RAVE}, the detector speed
$v_{\rm lab}\equiv|\bm v_{\rm lab}|=232\,\mathrm{km/s}$, and
$\rho_\chi=0.3\,\GeV\,\mathrm{cm}^{-3}$~\cite{LewinSmith1996}. These values
are fixed in the search and in the statistical analysis, and the time
dependence of $\bm v_{\rm lab}$ is neglected; Appendix~\ref{app:halo}
varies $v_0$, $v_{\rm esc}$ and $v_{\rm lab}$.
Endothermic rates are dominated by
speeds close to $v_{\rm esc}+v_{\rm lab}=776\,\mathrm{km/s}$ and therefore
depend more strongly on the halo than elastic
rates~\cite{FanReece2026Higgsino}.
The LZ analysis follows the conventions of
Ref.~\cite{Baxter2021Conventions}, $v_0=238\,\mathrm{km/s}$ and
$v_{\rm esc}=544\,\mathrm{km/s}$, for which the detector speed is
$254\,\mathrm{km/s}$ and $v_{\max}=798\,\mathrm{km/s}$. We use these
values only when comparing with published LZ results
(Appendix~\ref{app:detector-validation}).

\emph{Approximations.} The predicted spectra rest on the leading-order
nonrelativistic expansion, checked as described above; on one-body nuclear
currents, with two-body currents~\cite{Hoferichter2015Chiral} neglected; on
the shell-model densities, whose uncertainty at $q\simeq0.25$--$0.4\,\GeV$, the largest momentum transfers of the computed range, is not quantified here; on the standard halo model (Appendix~\ref{app:halo}); and on contact polynomials and pole terms
that do not depend on $s$. Spectra are computed for true recoil energies between $1$ and
$700\,\keV$, without extrapolation beyond this range.

\emph{Proton--neutron cancellation.} For a pointlike $^{131}$Xe nucleus
the coherent amplitude $Zc_1^p+(A-Z)c_1^n$ of the benchmark is 14\% of its
proton part at the maximum of the low-energy lobe and vanishes at
$43.5\,\keV$. With the nuclear responses, which differ for protons and
neutrons, the minimum of the spectrum lies near $57\,\keV$ and forms the
upper edge of the lobe. When all neutron terms of the amplitude are
multiplied by a common factor of 0.90, 0.95, 0.98, 1.02, 1.05 and 1.10,
the rate at 30--$55\,\keV$ changes by factors of 2.17, 1.51, 1.19, 0.84,
0.64 and 0.44, and the rate at 200--$260\,\keV$ by factors of 1.20, 1.10,
1.04, 0.97, 0.92 and 0.85; the minimum moves from 66 to $48\,\keV$ between
the factors 0.95 and 1.10. With the mass and splitting fixed and the yield
and nuisance parameters refitted, $q_0$ is 13.15, 14.02, 14.38, 14.38,
13.70 and 10.74 at these factors, against 14.48 without rescaling, and
falls by one unit at 0.92 and 1.06. A common multiplicative change of the neutron matrix elements
across isotopes and momentum transfers is equivalent to this rescaling: it changes the neutron couplings inferred from the data by the
inverse factor and leaves the fitted xenon spectrum unchanged.

\section{Statistical calibration}
\label{app:statistics}

\emph{Pseudo-experiments.} Starting from the background-only fit to the
data, $\hat{\hat{\bm\theta}}$, each pseudo-experiment draws the bin counts from
Poisson distributions. We redraw the auxiliary measurements from Gaussian distributions around their predicted
values at $\hat{\hat{\bm\theta}}$, with the measured covariances. Let $\bm z$ contain the calibration components of
$\bm\theta$, with covariance matrix $V$, and let $\bm z_{\rm bkg}$ denote
their values at $\hat{\hat{\bm\theta}}$. We draw the calibration centers
$\bm z_0\sim\mathcal N(\bm z_{\rm bkg},V)$. The corresponding term
in $-\ln L$ is $\tfrac12(\bm z-\bm z_0)^{\sf T}V^{-1}(\bm z-\bm z_0)$.
The physics, the likelihood and
the detector response are unchanged; only the observed counts, the auxiliary measurements and the calibration centers are replaced.

\emph{Local ensemble.} For a fixed signal template, that is, an amplitude at fixed $m_\chi$ and $\delta$, and a nonnegative signal yield, the asymptotic null distribution of $q_0$ is an equal mixture of a point mass at zero and $\chi^2_1$ under the usual regularity
conditions~\cite{Wilks1938,Chernoff1954,Cowan2011Asymptotic}. Each of 2000 pseudo-experiments is fitted under
both hypotheses with the profile code used for the data. The
background-only fit starts from the background-only parameters of the
data. The signal fit uses two starts, the background-only parameters with
$S=0.8$ and the best signal fit of the data, and keeps the lower $-\ln L$.
Both fits succeed in 1994 pseudo-experiments, and none reaches
$q_0^{\rm obs}$. For these completed fits the one-sided binomial 95\%
upper limit is $p_{\rm up}=1-0.05^{1/1994}=1.50\times10^{-3}$,
corresponding to $Z_{\rm loc}\ge2.97\sigma$. The other six stop with the error ``invalid capture fractions''; counting all six as above $q_0^{\rm obs}$ would give $p=6/2000$, or $2.75\sigma$. Above $q_0=1$, 4, 6 and 9 the pseudo-experiments give tail
fractions of 0.114, 0.022, 0.011 and 0.0035, compared with the asymptotic
0.159, 0.023, 0.0072 and 0.0013. Above $q_0=6$ the empirical tail fraction exceeds the asymptotic prediction.

\emph{Global ensemble.} The grid $\Omega$ contains 20 masses logarithmically spaced from $10\,\GeV$ to $10\,\TeV$. At each mass we take
$\delta=f\,\delta_{\max}(m_\chi)$ [Eq.~\eqref{eq:deltamax}], with 15
values of $f$ linearly spaced from 0.04 to 0.96. We specified the grid after identifying the benchmark and before generating
its background-only ensemble. The 300 grid templates
and the benchmark enter the ranking pool. Four grid templates,
all above $1\,\TeV$, failed the numerical checks of
Appendix~\ref{app:coefficients-checks} and were excluded for both data
and pseudo-experiments, leaving 296 grid templates and the benchmark.
For every retained template $j$ we compute the
expected signal per selected event in each bin, $\tilde s_{ij}$, at the nuisance
values of the background-only fit to the data. For the data and for
each pseudo-experiment we fit the background alone to obtain the expected
counts $b_i$. Holding the nuisance parameters at that fit, we rank the
templates by
\begin{equation}
  q_{0,j}^{\rm fast}
  =2\max_{0\le S\le100}
   \left[\sum_{i:n_i>0}n_i\ln\!\left(1+\frac{S\tilde s_{ij}}{b_i}\right)
          -S\sum_i\tilde s_{ij}\right].
  \label{eq:fast-scan}
\end{equation}
An empty bin contributes its signal expectation to the second sum, even
when $b_i=0$. We take the three highest-ranked templates and refit any
with positive fast statistics, profiling the nuisance parameters from
two starting points. Only the full refits enter the maximum. For the
grid-only statistic we omit any benchmark refit at this step, keeping
the same ranking pool. On the data, the three refitted templates are
the benchmark ($q_0=14.48$), the
grid point at $183.3\,\GeV$ and $174.9\,\keV$ ($12.67$), and the grid point
at $263.7\,\GeV$ and $162.1\,\keV$ ($11.69$). None of the 1000
pseudo-experiments fails. The two
pseudo-experiments above the grid-only threshold of 12.67 reach 15.95, at
$127.4\,\GeV$ and $176.3\,\keV$, and 14.05, at $61.6\,\GeV$ and
$133.2\,\keV$. In eight pseudo-experiments the benchmark is among the
three refitted templates, and the grid-only statistic is the larger of the
other two refits. One of the eight is the pseudo-experiment at 15.95,
counted above; in the other seven the statistic is below 4.4. The usual plus-one estimate of the grid-only tail gives $p=3/1001$
or $2.75\sigma$, compared with $2.88\sigma$ from $2/1000$.

\emph{Zero-background bins in the fast scan.} In the original
measured-prior ensemble, 84 of the 1000 distinct seeds had an undefined
fast ranking when a bin had $n_i=b_i=0$. We repeated the ranking and the
full fits for those 84 seeds using Eq.~\eqref{eq:fast-scan} and the
original templates. The grid-only statistic increased by more than
$10^{-6}$ in 76 cases, with a largest increase of 5.77. Its largest
corrected value among the 84 was 6.96, below the observed grid threshold
of 12.67. The ensemble median moved from 1.36 to 1.52. The same two
seeds (50726 and 50864) populate the measured-prior tail, giving
$p=2/1000$. The fit to the data has a finite fast ranking, and the
fixed-template local fits do not use the ranking step.

\emph{Number of refitted templates.} We repeated the calculation with the
ten best templates refitted instead of three, for the 100
pseudo-experiments with the largest statistics (101 for the flat prior)
and for 50 others chosen at random. For both priors the values on the data
do not change, nor do the numbers of pseudo-experiments above them. The
largest increase in a pseudo-experiment is 0.73 for the measured prior and
1.69 for the flat prior, and none crosses the observed value. The pseudo-experiments not repeated lie at least 7.4 (measured) and 4.1 (flat) below the observed grid-only values, more than any increase.

\emph{Flat prior on $L_z$.} We remove the unit-width Gaussian constraint term of $L_z$ from every likelihood, for the data, each template and each pseudo-experiment, and keep the bound $|L_z|\le4$. $L_z$ is uncorrelated with the other
constrained parameters, so this removes the constraint completely. The
templates and the generating point of the pseudo-experiments are
recomputed at the flat-prior background-only fit, where $L_z$ moves from
$-1.31$ to $-3.06$; the amplitudes, the seeds and the statistic are
unchanged.
In the local ensemble eight of 2000 pseudo-experiments fail; counted as above $q_0^{\rm obs}$, they would give $2.51\sigma$ instead of $2.88\sigma$.

\emph{Statistical uncertainty.} With 68\% Clopper--Pearson
intervals~\cite{ClopperPearson1934}, the global significances for the
measured prior are $2.60$--$3.19\sigma$ on the grid alone, with a one-sided 95\%
lower bound of $2.50\sigma$, and $2.72$--$3.58\sigma$ with the benchmark
included. For the flat prior, four of 1992 pseudo-experiments lie above
$q_0^{\rm obs}=10.41$ ($2.69$--$3.08\sigma$), seven of 1000 above the
grid-only $q_{0,\max}^{\rm obs}=9.28$ ($2.30$--$2.62\sigma$), and five of 1000
above 10.41 with the benchmark included ($2.39$--$2.77\sigma$).

\section{Implementation and validation of the recast}
\label{app:reproducibility}
\emph{Evaluator and inputs.} All results use the evaluator version
deterministic-evaluator-0.30.1 at commit 93b27ac of the analysis code,
with evaluator-source hash d55f14e6\ldots\ and data-set hash
7a59d16e\ldots\ (SHA-256). The code labels them as its approximate-recast
tier: results that rest on a reconstruction of the experimental likelihood
from public information. The detector
response is the EFT2024 moment bundle, built with NEST at commit
541b6430~\cite{NESTcode}, and the nuclear densities are those distributed
with \textsc{dmscatter} at commit d5c4046b~\cite{Gorton2023dmscatter}. The
input files are stored with Git LFS; a copy of the repository without them
contains only pointers and cannot reproduce the results. The values of
$q_0$ quoted for the campaign and the benchmark refer to the reference
background model.

\emph{Statistical analyses.} The significance study, the profile scans and the lobe fits ran after the campaign with Python 3.12.16, NumPy 2.5.3
and SciPy 1.18.1 on macOS (arm64), one thread per process; the repository
pins the same NumPy and SciPy versions. This code calls the functions of
the repository without modifying them. The schema check of the search accepts only the standard halo; the halo variations of Appendix~\ref{app:halo} pass all other checks of the search and are evaluated with the same forward model and fit. Pseudo-experiments are drawn with
\texttt{numpy.random.default\_rng(seed)}, with seeds 1000--2999 for the
local and 50000--50999 for the global ensemble, for both priors on $L_z$.
Replaying the benchmark reproduces the stored
$q_0=14.477169651395343$ exactly, and recomputing the data and three
pseudo-experiments (seeds 50000, 50726 and 50864) from scratch reproduces
their recorded statistics without difference. For the measured-prior grid scan we count each distinct seed once.
Duplicate records of a seed give identical scientific outputs.

\emph{Identifiers.} The benchmark is point r0311\_p0177 of round 311
(structure identifier e003146a\ldots), stored in the archive
sm200-results-C313-20261201.tar.gz (SHA-256 fbea04c7\ldots) of the release
sm200-backup-20261201. The pilot of Appendix~\ref{sec:benchmarks} is run 8834980 of 11 November 2026.

\subsection{Detector inputs and validation}
\label{app:detector-validation}

The science and veto-tagged samples use the same 17 S1c bins between
3 and 600\,phd and 56 bins in $\log_{10}(\mathrm{S2c}/\mathrm{phd})$ between
2.75 and 4.15. Table~\ref{tab:lz-sample-check} gives the sample counts.
The accidental-coincidence control uses events with unphysical drift
times; the multiple-scatter control uses multiple scatters in which only one ionization signal is detected~\cite{LZExtended2026,LZExtendedHEPData}.

\begin{table}[t]
  \caption{Observed counts and fitted background-only expectations in
  the five LZ samples used in the recast.}
  \label{tab:lz-sample-check}
  \begin{ruledtabular}
    \begin{tabular}{lrrr}
      Sample & Bins & Observed & Expected \\
      \colrule
      Science              & 952 & 1710 & 1711.8 \\
      Prompt veto tag      & 952 &   66 &   65.9 \\
      Delayed veto tag     & 952 &   55 &   52.2 \\
      Accidental control   &   1 &    3 &    2.0 \\
      Multiple-scatter control & 12 & 25 & 25.0
    \end{tabular}
  \end{ruledtabular}
\end{table}

\emph{Response and efficiency.} We use NEST EFT2024 scintillation and
ionization moments at liquid xenon density $2.9\,\mathrm{g\,cm^{-3}}$ and
drift field $97\,\mathrm{V\,cm^{-1}}$~\cite{NESTcode}. The gain constraints
are $g_1=0.110\pm0.002$\,phd per photon and $g_2=34.5\pm1.1$\,phd per
electron~\cite{LZExtended2026}. At each true recoil energy we integrate
the joint response over the measured bins, normalize the bin probabilities
inside the analysis window to unity, and multiply them by the efficiency
inferred from the published anchors: a 96\% plateau and 50\% efficiency
at 5.4 and $269.9\,\keV$. The response above the calibrated energy range
is an extrapolation. As a check of Eq.~\eqref{eq:science-signal}, summing
the tabulated spectrum of Fig.~\ref{fig:benchmark} on its $1\,\keV$ grid
with the nominal response and an exposure of $1{,}036{,}200\,$kg\,d gives
7.92995 selected events, compared with 7.93061 from the benchmark fit
using its recoil-energy quadrature.

\emph{Background inputs.} The residual electron-recoil yields float by
S1c interval in the science and prompt-tagged samples. Their science
total is constrained to $1674\pm161$ events after removing $^{124}$Xe
and $^{125}$I from the published prefit electron-recoil estimate.
We normalize the nine $^{124}$Xe double-electron-capture branches using
the measured half-life $(1.09\pm0.14\pm0.05)\times10^{22}\,\mathrm{yr}$
and a common fitted survival fraction between zero and
one~\cite{LZ2025Xe124DEC}. We use measured fractions for the K, L and M
lines of $^{125}$I. The neutron model has nine elastic-scattering spectra
with free weights and prompt and delayed tag probabilities of
$0.05\pm0.01$ and $0.87\pm0.02$. The tagged data constrain its
normalization. The atmospheric and solar neutrino normalizations have
relative uncertainties of 18\% and 10.5\%, respectively.

For the ratio of the charge yield following a single L-shell vacancy to that of a $\beta$ recoil at the same energy, we use the LZ
measurement at $5.19\,\keV$ quoted in
Sec.~\ref{sec:data}~\cite{LZ2025InnerShell}.
A unit change in $L_z$ corresponds to one standard uncertainty in this
ratio. We use the ratio directly for LN capture and propagate it
through the recombination model for LL and LM. We use the M-shell
measurement $0.913\pm0.041$ for MM capture and assume a ratio of 0.9
for the other $^{124}$Xe branches and the $^{125}$I lines. The reference
fit takes the charge-yield and gain calibration measurements to be
uncorrelated.

\emph{Validation checks.} Refitting the benchmark after the search
reproduces its signal yield, $S=7.93$ events, and its $q_0$. With the
benchmark signal included, one science bin, away from the bins that carry
the signal, remains discrepant: seven events are observed for 1.45
expected at $150<\mathrm{S1c}/\mathrm{phd}<175$,
$4.025<\log_{10}(\mathrm{S2c}/\mathrm{phd})<4.05$. An earlier comparison of NEST moment templates
with the published electron- and nuclear-recoil bands met the adopted
mean and quantile tolerances at 10 of 12 comparison points. The largest
electron-recoil quantile difference was 0.043 in
$\log_{10}(\mathrm{S2c}/\mathrm{phd})$. The non-Gaussian response
described below gives a window acceptance of 0.541 at $269.9\,\keV$, compared with
$0.539\pm0.007$ from direct NEST simulation near that energy with an S2
cut. These window checks do not independently measure the 50\% efficiency
after all selections, which enters our recast as an input.

\emph{Comparison with published LZ results.} LZ published 90\% intervals
and local significances for a constant isoscalar $\mathcal O_1$
interaction, $c_1^p=c_1^n$ independent of $q$, at $m_\chi=0.4$, 1 and
$4\,\TeV$ and seven splittings between 0 and
$350\,\keV$~\cite{LZExtendedHEPData}, 20 models in all, because $350\,\keV$ is not accessible at $0.4\,\TeV$. We fit the same models with the
likelihood of Sec.~\ref{sec:likelihood} and the halo parameters of the LZ
analysis (Appendix~\ref{app:recoil-inputs}). Our intervals are the ranges
of the coupling in which $-2\ln L$ lies within 2.71 of its minimum, and
the expected limits are obtained from the background-only expectation in
place of the data~\cite{Cowan2011Asymptotic}. Table~\ref{tab:o1} gives the
results.

\begin{table*}[t]
  \caption{The recast compared with the LZ results for a constant
  isoscalar $\mathcal O_1$ interaction~\cite{LZExtendedHEPData}, with the
  LZ halo parameters. Each entry is the range over $m_\chi=0.4$, 1 and
  $4\,\TeV$ (1 and $4\,\TeV$ at $350\,\keV$). $Z$ is the local
  significance, from pseudo-experiments for LZ and $\sqrt{q_0}$ for the
  recast. The last three columns are ratios of the recast to LZ for the
  upper end of the 90\% interval of the coupling and for the median
  expected limit (measured prior).}
  \label{tab:o1}
  \begin{ruledtabular}
    \begin{tabular}{ccccccc}
      $\delta$ [keV] & $Z$, LZ & $Z$, measured $L_z$ & $Z$, flat $L_z$ &
      Limit, measured & Limit, flat & Expected limit \\
      \colrule
      0 & 0.0 & 0.00 & 0.00 & 1.68--1.76 & 1.37--1.45 & 1.15--1.19 \\
      50 & 0.0 & 0.42--0.65 & 0.00 & 1.61--1.90 & 1.27--1.47 & 1.11--1.13 \\
      150 & 2.2--2.3 & 2.35--2.43 & 1.52--1.70 & 1.32--1.34 & 1.23--1.25 & 0.96--0.97 \\
      200 & 2.6--2.7 & 1.86--2.03 & 1.77--1.91 & 1.05--1.11 & 0.96--1.00 & 0.93--0.98 \\
      250 & 2.9 & 2.13--2.18 & 2.14--2.19 & 0.95--0.96 & 0.95--0.96 & 0.90--0.92 \\
      300 & 2.9--3.0 & 2.35--2.42 & 2.36--2.43 & 0.91--0.98 & 0.91--0.98 & 0.85--0.90 \\
      350 & 3.3 & 2.66--2.79 & 2.67--2.80 & 0.88--0.92 & 0.88--0.92 & 0.80--0.87
    \end{tabular}
  \end{ruledtabular}
\end{table*}

For $\delta\ge250\,\keV$ the fitted yield is one event and the two priors agree. At the four points where LZ reports a nonzero
lower end of the interval, ours is 0.5--0.7 times the published value.
At $\delta=150\,\keV$ the event bin still contributes about three
quarters of $q_0$. With the flat prior the significance is
0.5--$0.7\sigma$ below the published value, as at larger splittings. With
the measured prior it agrees with the published value, but only because
the low-energy events of the signal remove the pull on $L_z$; this
agreement is accidental. For
$\delta\le50\,\keV$ the published limits lie at 0.8--1.1 times the LZ
median expectation, whereas ours lie at 1.2--1.5 times our own with the
measured prior and at 0.95--1.1 times with the flat prior. The weaker
limits with the measured prior have the same origin: the background-only
fit pulls $L_z$ to $-1.31$, and a low-energy signal lets it return. In selected
events, the published
limits correspond to 2.7--3.3, 3.6--5.4 and 8.3--8.6 events for
$\delta=0$, 50 and $150\,\keV$, and ours to 8.2--9.2, 12.9--14.0 and
14.9--15.1. With the halo of Appendix~\ref{app:recoil-inputs} instead of
that of LZ, our limits for $\delta\ge300\,\keV$ would exceed the published
ones by factors of 1.7--6.5, because rates near the kinematic threshold
depend steeply on $v_{\max}$.

Two further quantities can be compared with
Ref.~\cite{LZExtended2026}. The background-only fit gives 1678 residual
electron recoils, 19.2 events from $^{124}$Xe, 12.0 from $^{125}$I and
2.2 accidental coincidences, where the LZ fit has 1677, $22.6\pm5.0$,
$9.8\pm2.3$ and $2.6\pm0.6$. The event lies $1.7\sigma$ below the median of our
nuclear-recoil band and $7.4\sigma$ below that of our electron-recoil band
at its S1c; LZ quotes $1.5\sigma$ and $6.7\sigma$.

\emph{Non-Gaussian response.} As a check of the moment-matched Gaussian
response we rebuilt all detector-dependent templates with a response that
keeps the recombination fluctuations as a skewed mixture and integrates
over the linear S1 and S2 signals. These templates are computed at fixed
gains, which we set to the values of the background-only reference fit;
with the Gaussian response this choice changes $q_0$ of the benchmark
from 14.48 to 14.34. With the non-Gaussian response $q_0=13.71$ when the
residual electron-recoil yields float in every S1c interval, and 15.39
when the yields above $350\,$phd, where the electron-recoil band lies
outside the window, are fixed to the rate measured below $200\,$phd. For
the flat prior the last three values are 10.31, 8.92 and 10.62, and for the
$1\,\TeV$ $\mathcal O_1$ model with $\delta=300\,\keV$ they are 5.54,
2.94 and 4.62. The decrease with floating yields comes from the interval
that contains the event: with the flatter non-Gaussian tail the
background-only fit raises its yield to 0.81 events, $4\times10^3$ times
the yield expected from the rate measured below $200\,$phd and 77 times
the total background that LZ quotes above $500\,$phd. The non-Gaussian response also describes the data
worse, with $-\ln L$ of the background-only fit larger by 51, and
predicts 0.09--0.9 background events above $500\,$phd. We therefore keep
the Gaussian response. Neither response predicts the normalization of the
electron-recoil tails at high S1c, which remains the main uncertainty in
the background of the event bin; LZ likewise notes an uncertainty in
projecting electron-capture decays into the tails of their distributions
that its inference does not include~\cite{LZExtended2026}.

\section{Profile-likelihood scans}
\label{app:scans}

\subsection{Scan in mass and splitting}
\label{app:scan2d}

\emph{Grids.} The scan covers 30
masses between $20\,\GeV$ and $10\,\TeV$ and $\delta=0$--$400\,\keV$ in
steps of $10\,\keV$, refined around the benchmark to steps of
1--$2\,\keV$ in $\delta$ and about 12\% in mass, and to $2\,\GeV$ near the
lower mass bound, for both priors on
$L_z$. Points beyond the endothermic limit of Eq.~\eqref{eq:deltamax} are
kinematically forbidden. At the benchmark and at the point of $\Omega$ with the largest $q_0$ the scan reproduces the values of the significance study to all printed digits.

\emph{Structure of the allowed region.} At $126\,\GeV$, below the lower
bound on the mass, $\Delta\chi^2=5.87$ and 5.88 for the two priors. The
scan has three branches. The core
branch, with $\delta\simeq165$--$175\,\keV$ and
$m_\chi\gtrsim135\,\GeV$, describes both the low-energy bins and the
event; it lies at $\delta/\delta_{\max}\simeq0.72$, away from the
kinematic limit. On the light branch with $m_\chi\lesssim120\,\GeV$,
the preferred splittings place the recoil endpoint below the event.
This branch describes only the low-energy bins and lies
at $\Delta\chi^2=7.9$ for
both priors. A high-splitting branch with
$\delta\simeq190$--$330\,\keV$ describes only the event, with about one
selected signal event, and lies at $\Delta\chi^2=5.9$ for the measured
prior but only 1.9 for the flat prior. These offsets agree with the single-lobe fits of Table~\ref{tab:overlap}: for the measured prior the low-energy lobe alone lies 8.3 below the full fit and the high-energy lobe alone 6.2 below, and for the flat prior the latter lies 2.1 below. For $\delta\le100\,\keV$ the structure does not improve on
the background-only fit, $\Delta\chi^2=14.5$ and 10.4.

\emph{Couplings.} The common factor $\alpha$ multiplies the contact
coefficient and each product of two vertex couplings. At the best scan point
$\alpha C=5.0\times10^{-6}\,\GeV^{-2}$, and the pole products
$(\alpha g_{\chi,k}^S g_{p,k}^S,\alpha g_{\chi,k}^S g_{n,k}^S)$ are
$(4.6\times10^{-9},1.2\times10^{-8})$ for the $11\,\MeV$ scalar and
$(1.3\times10^{-8},-3.1\times10^{-8})$ for the $91\,\MeV$ scalar.
The normalization is correlated with the mass. At the best scan point
$\alpha=498$, against 510.8 at the benchmark, and along the line of best splittings it decreases from about 680 at $141\,\GeV$ to
about 120 at $500\,\GeV$. The unitarity bound is not active anywhere in
the 95\% region. With independent lobe normalizations, the 68\% range of
$r_{\rm low}$ gives 1.3--4.0 recoils per tonne-year at 30--$55\,\keV$
(Table~\ref{tab:overlap}). Using $r_{\rm high}$ to normalize the entire
benchmark spectrum to the high-energy lobe alone gives 0.8--6.1 recoils
per tonne-year in the same low-energy window.

\emph{Conditions.} The ranges of Sec.~\ref{sec:ranges} use asymptotic
thresholds and hold for fixed coupling ratios, fixed pole masses and a fixed contact structure. The background-only calibration of $q_0$ in Sec.~\ref{sec:significance}
does not calibrate the coverage of these parameter intervals. In particular,
the regularity conditions of Wilks' theorem may fail near the kinematic
boundary. To show the sensitivity to the fixed inputs, Appendix~\ref{app:mediator} releases
the mass and strength of the second pole, and Appendix~\ref{app:halo}
varies the halo. The endpoints are interpolated on the grid.

\subsection{Scan of the second pole mass}
\label{app:mediator}
The scan of Appendix~\ref{app:scan2d} keeps both pole masses and all coupling
ratios at their benchmark values. Here the mass $m_2$ of the heavier
scalar is scanned together with $m_\chi$ and $\delta$, and its coupling to
the dark sector is multiplied by a real factor $\rho$. This factor may
change sign and leaves the ratio of the proton and neutron couplings of
the second pole unchanged. At every point $\rho$ is profiled together with
$S$ and the nuisance parameters. The results with $\rho=1$ are kept for
comparison; at $m_2=91\,\MeV$ they are those of Fig.~\ref{fig:scan}.

The factor $\rho$ is needed because a change of $m_2$ at fixed couplings
also changes the size of the second pole. Moving it from 91 to
$200\,\MeV$ reduces its term by a factor of 0.33 at $q=0.087\,\GeV$ and 0.69
at $q=0.25\,\GeV$, so without $\rho$ the scan would mainly measure the
coupling. One factor suffices because the coherent response of xenon
depends mainly on $Z_Tc_1^p+(A_T-Z_T)c_1^n$, where $Z_T$ and $A_T$ are
the proton number and mass number of isotope $T$. The neutron-to-proton
ratio $(A_T-Z_T)/Z_T$ varies only between 1.30
for $^{124}$Xe and 1.52 for $^{136}$Xe, so the proton--neutron ratio of the
second pole is nearly degenerate with $\rho$. We quote the fitted strength
as
\begin{equation}
  \tilde\rho=\rho\,\frac{(91\,\MeV)^2+\Lambda_{\rm ref}^2}
  {m_2^2+\Lambda_{\rm ref}^2},
  \label{eq:rho-tilde}
\end{equation}
the term of the second pole at $q=\Lambda_{\rm ref}$ relative to that of
the benchmark. The reference scale $\Lambda_{\rm ref}=0.25\,\GeV$ is close
to the momentum transfer of a $248\,\keV$ recoil on xenon, $0.246\,\GeV$.
The amplitude is linear in $\rho$, so at fixed nuisance parameters the
expected signal in every bin is a quadratic function of $\rho$.

\emph{Procedure.} At every point the amplitude with $\rho=1$ is first fitted as
in Sec.~\ref{sec:ranges}, so that at $m_2=91\,\MeV$ the scan coincides with
Fig.~\ref{fig:scan}. Three exact evaluations of the forward model, at
$\rho=0$ and $\pm1$, fix the quadratic dependence of the expected signal on
$\rho$. With the nuisance parameters held at the $\rho=1$ fit, the fast
statistic of Eq.~\eqref{eq:fast-scan} is maximized over 2001 values of
$\tilde\rho$ with $|\tilde\rho|\le30$. The best local maximum, and a second
one if it lies within 2 in $q_0$, is then refitted with the exact amplitude and all consistency checks, with $S$ and all nuisance parameters free. The grid
comprises $m_\chi=126$, 140.5, 157.4, 176.3, 197.4, 247.7, 389.8 and
$965.5\,\GeV$ and $10\,\TeV$; $\delta=146$, 152, 158, 162, 166, 170, 174,
178, 184, 190 and $196\,\keV$; and the 15 values
$m_2=91\times1.35^n\,\MeV$ with $n=-6,\ldots,8$, from 15\,MeV to 1\,GeV.
A coarse high-splitting branch adds $m_\chi=324$ and $617\,\GeV$ with
$\delta=230$, 280 and $330\,\keV$, for 1575 points per prior. The
splittings 146, 152, 190 and $196\,\keV$ were added in a second pass with
the same procedure, after a first pass on 158--$184\,\keV$ had left the
95\% interval of $\delta$ open at both ends.

\emph{Validation.} At $m_2=91\,\MeV$ and $\rho=1$ the scan reproduces the
two-dimensional scan bit for bit at all 164 points that the grids share
for the two priors, and the quadratic decomposition reproduces direct
evaluations of the rate to $6\times10^{-11}$. Profiles in $\rho$ with full
fits at 18 points along the line of best splittings confirm the selected strength for the
measured prior. For the flat prior three of them lie up to 0.16 above the
scan, so flat-prior values of $\Delta\chi^2$ away from this line may be
too high by 0.1--0.2. We refitted isolated local minima from neighboring
points and excluded six numerical failures from the profiles. The point $(m_\chi,\delta)=(324\,\GeV,330\,\keV)$ is kinematically forbidden.

The ends of the $m_2$ range are structures without a distinct second
pole. As $m_2\to m_1$ the two poles merge, and for $m_2$ well above the
largest momentum transfer, $0.267\,\GeV$, the second pole acts as a
contact term. The difference in $\Delta\chi^2$ between the best $m_2$ and
these limits measures how much the fit gains from a pole at the scale of
the recoil momenta. It is not a significance for a second pole: $m_2$ is undefined at
$\rho=0$, and the limits $m_2\to m_1$ and $m_2\to\infty$ are boundaries,
so Wilks' theorem does not apply. Nor is
the maximum of $q_0$ over the enlarged space a new significance: the
global significance of Sec.~\ref{sec:significance} refers to the grid $\Omega$, and an enlarged space would require new
pseudo-experiments.

\begin{figure*}[t]
  \centering
  \includegraphics{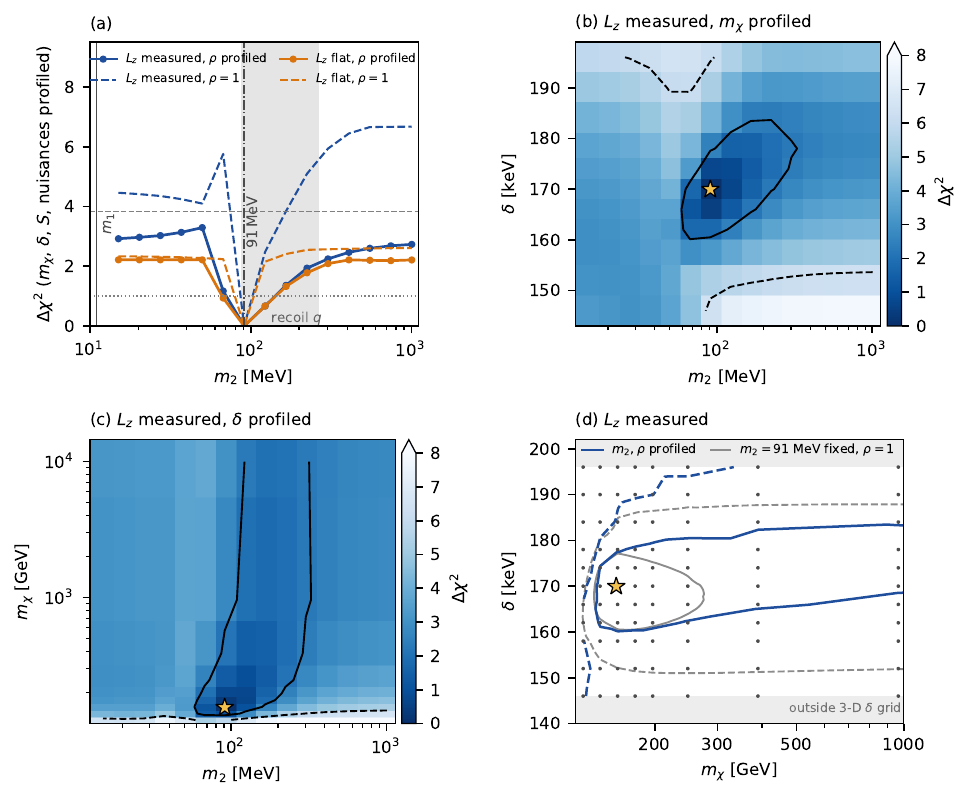}
  \caption{Scan in $(m_\chi,\delta,m_2)$ with the strength of the second
  pole profiled. (a)~$\Delta\chi^2$ versus $m_2$ for the measured (blue)
  and flat (orange) priors on $L_z$; dashed lines keep the benchmark
  couplings, and the gray band is the range of $q$ of the benchmark
  recoils. (b),(c)~$\Delta\chi^2$ in $(m_2,\delta)$ and $(m_2,m_\chi)$ for
  the measured prior. (d)~The 68\% and 95\% regions in $(m_\chi,\delta)$
  with $m_2$ and the strength profiled (blue) and with the benchmark
  couplings (gray).}
  \label{fig:mediator}
\end{figure*}

\emph{Results.} Figure~\ref{fig:mediator} and Table~\ref{tab:mediator}
give the results. In Fig.~\ref{fig:mediator}(a) the vertical lines mark
$m_1=11\,\MeV$ and the benchmark value $m_2=91\,\MeV$, the gray band $q=0.087$--$0.267\,\GeV$, and the horizontal lines $\Delta\chi^2=1$ and 3.84.
In panels (b)--(d) the contours are $\Delta\chi^2=2.30$ (solid) and 5.99
(dashed) and the star marks the benchmark; the color scale is capped at
8. The gray contours of panel (d) are those of Fig.~\ref{fig:scan} for the measured prior; the
dots are the grid points, and outside the range of the grid in $\delta$
(shaded) the blue contours are truncated. All regions use asymptotic
thresholds. For both priors the largest $q_0$ is that of the benchmark itself, at $m_2=91\,\MeV$ with the benchmark couplings. With the benchmark couplings held fixed ($\rho=1$) and the measured prior, $m_2$ would appear confined
to 74--$166\,\MeV$ at 95\%, but this reflects the normalization of the
second pole, which changes with its mass, and not the mass itself. With
$\rho=0$ and the measured prior, the largest $q_0$ among nine points along the line of best splittings of Fig.~\ref{fig:scan} is 7.24, at $m_\chi=10\,\TeV$ and
$\delta=178\,\keV$; these points are not a full scan in $(m_\chi,\delta)$.

The constrained parts of the $(m_\chi,\delta)$ region are stable
[Fig.~\ref{fig:mediator}(d)]: the 95\% lower bound on the mass does not change, and the 68\% interval of $\delta$ moves by at most $1.2\,\keV$. The 68\% mass interval widens and
the weak 95\% upper end of the mass disappears, because $m_2$ and $m_\chi$
both change the shape of the spectrum. For the measured prior the 95\%
interval of $\delta$ widens on both sides (Sec.~\ref{sec:ranges}). Between
158 and $146\,\keV$, $\Delta\chi^2$ stays at 2.9--3.0, with best fits that
have a light second pole, $m_2\simeq15$--$27\,\MeV$, at
$m_\chi\simeq250\,\GeV$ and $\tilde\rho\simeq0.8$; on the same grid with
$m_2=91\,\MeV$ and the benchmark couplings, $\Delta\chi^2$ is already 5.6
at $152\,\keV$. With the flat prior $\Delta\chi^2$ stays below 2.5 from 146
to $196\,\keV$, so neither end is bounded. Along the whole profile in $m_2$
at most 4\% of the signal of the core branch lies between 110 and
$130\,\keV$, so the two-lobe shape of the spectrum (Sec.~\ref{sec:benchmark}) does not depend on $m_2=91\,\MeV$. It does depend on the prior on $L_z$: with the
flat prior the best solution for $m_2$ below about 50\,MeV or above about
400\,MeV is the high-splitting branch, which describes only the
$248\,\keV$ event, at $\Delta\chi^2\simeq2.2$.

For the measured prior the profile in $m_2$ has its
minimum at the benchmark value and rises by at most 3.3 between 15\,MeV and
1\,GeV. A slight rise of $\Delta\chi^2$ at $m_2\simeq37$--$50\,\MeV$, where
the two poles partly cancel within the momentum range of the benchmark,
survives refits from neighboring points.

\begin{table}[tbp]
  \caption{Results of the scan in $(m_\chi,\delta,m_2)$, with the strength
  of the second pole profiled unless $\rho=1$ is stated. Intervals use
  asymptotic thresholds; ``none'' means no bound within the grid,
  $15\,\MeV\le m_2\le1\,\GeV$ and $146\le\delta\le196\,\keV$, and a
  one-sided entry means that the other end lies outside it. The ranges of
  $\tilde\rho$ [Eq.~\eqref{eq:rho-tilde}] and of the selected signal
  events below and above a true recoil energy of $120\,\keV$, $S_{\rm low}$
  and $S_{\rm high}$, refer to the core branch along the profile in $m_2$;
  the ends of the $m_2$ range are 15\,MeV and 1\,GeV, and $\Delta\chi^2$ at
  $\rho=0$ is taken at the best point.}
  \label{tab:mediator}
  \begin{ruledtabular}
    \begin{tabular}{lcc}
      & Measured $L_z$ & Flat $L_z$ \\
      \colrule
      Largest $q_0$ & 14.48 & 10.41 \\
      $m_2$, 68\% & 70--$142\,\MeV$ & 66--$143\,\MeV$ \\
      $m_2$, 95\% & none & none \\
      $\Delta\chi^2$ at the $m_2$ ends & 2.92, 2.73 & 2.21, 2.21 \\
      $m_2$, 68\%, $\rho=1$ & 86--$103\,\MeV$ & 80--$105\,\MeV$ \\
      $m_2$, 95\%, $\rho=1$ & 74--$166\,\MeV$ & none \\
      $\Delta\chi^2$ at $\rho=0$ & 12.40 & 10.41 \\
      $\tilde\rho$ & 0.77--2.0 & 0.88--1.66 \\
      $m_\chi$, 68\% & 140--$257\,\GeV$ & 141--$313\,\GeV$ \\
      $m_\chi$, 95\% & $\ge131\,\GeV$ & $\ge131\,\GeV$ \\
      $\delta$, 68\% & 164.3--$175.5\,\keV$ & 163.8--$176.2\,\keV$ \\
      $\delta$, 95\% & $\le193\,\keV$ & none \\
      $S_{\rm low}$ & 5.7--7.1 & 4.9--6.9 \\
      $S_{\rm high}$ & 0.8--1.4 & 0.8--1.2
    \end{tabular}
  \end{ruledtabular}
\end{table}

These results share the conditions of Appendix~\ref{app:scan2d} and add
three. First, the grid covers $\delta=146$--$196\,\keV$:
for $m_2=27$ and $37\,\MeV$ the best points of the measured prior lie at
its lower edge, so the $\Delta\chi^2$ values there are upper bounds, and
the lower end of the 95\% interval of $\delta$ is not determined. Second, the mass
grid ends at $10\,\TeV$, where the reduced mass has saturated, so the profile
is flat there rather than cut off. Third, only the mass and the overall
strength of the second pole are released; the first pole, the contact term
and all proton--neutron ratios remain those of the benchmark.

\subsection{Halo dependence}
\label{app:halo}

The scans above use the standard halo of Appendix~\ref{app:recoil-inputs}.
We repeat the scan in $(m_\chi,\delta)$ with the measured prior for five
other sets of halo parameters: escape speeds of 498, 528, 580 and
$608\,\mathrm{km/s}$, which span the 90\% interval of
Ref.~\cite{Smith2007RAVE}, and $v_0=238\,\mathrm{km/s}$ with
$v_{\rm lab}=250\,\mathrm{km/s}$, close to the values 238 and $254\,\mathrm{km/s}$ of Ref.~\cite{Baxter2021Conventions}. The grid has 15 masses between 110 and
$500\,\GeV$ and $\delta=140$--$200\,\keV$ in steps of $2.5\,\keV$, refined
to $1\,\keV$ and 5\% in mass around the best point of each halo. The pole
masses and coupling ratios are those of the benchmark, and $\Delta\chi^2$
is taken within each halo. The halo was fixed in the search
(Appendix~\ref{sec:agent}); these fits use the same forward model and
likelihood but were not part of it, and their $q_0$ values are neither calibrated nor compared with its ranking.

\begin{table*}[t]
  \caption{Halo dependence of the benchmark structure for the measured
  prior on $L_z$. For each halo the table gives $q_0$ at the benchmark mass
  and splitting with only $S$ refitted, and the best point of the scan in
  $(m_\chi,\delta)$: its splitting with the 68\% interval, $q_0$, signal
  yield $S$, normalization $\alpha$, true rate between 30 and $55\,\keV$ on
  natural xenon, and the upper end of the recoil spectrum. The third row is the standard halo, for which the best point on this grid is the benchmark. The last column is $q_0$ at the same best point with
  the flat prior.}
  \label{tab:halo}
  \begin{ruledtabular}
    \begin{tabular}{cccccccccc}
      $(v_0,v_{\rm esc},v_{\rm lab})$ & $q_0$ at benchmark & $m_\chi$ &
      $\delta$ & $q_0$ & $S$ & $\alpha$ & Rate, 30--$55\,\keV$ & Endpoint &
      $q_0$, flat \\
      $[\mathrm{km/s}]$ & $(m_\chi,\delta)$ & [GeV] & [keV] & & & &
      [(t\,yr)$^{-1}$] & [keV] & \\
      \colrule
      $(220,498,232)$ & 6.51 & 179 & 160.0 (154.7--163.9) & 14.52 & 7.94 &
        390 & 2.50 & 299 & 10.45 \\
      $(220,528,232)$ & 13.77 & 161 & 166.0 (160.9--170.8) & 14.47 & 8.06 &
        463 & 2.58 & 295 & 10.40 \\
      $(220,544,232)$ & 14.48 & 156 & 169.9 (164.4--174.5) & 14.48 & 7.93 &
        511 & 2.49 & 300 & 10.41 \\
      $(220,580,232)$ & 12.91 & 143 & 177.5 (171.7--182.5) & 14.44 & 7.88 &
        615 & 2.45 & 306 & 10.38 \\
      $(220,608,232)$ & 11.11 & 130 & 183.5 (177.2--188.5) & 14.39 & 8.04 &
        851 & 2.56 & 294 & 10.32 \\
      $(238,544,250)$ & 13.95 & 145 & 174.0 (168.1--178.6) & 14.48 & 8.06 &
        409 & 2.58 & 289 & 10.40
    \end{tabular}
  \end{ruledtabular}
\end{table*}

Table~\ref{tab:halo} gives the results. At the benchmark mass and
splitting $q_0$ falls to between 6.51 and 13.95, but once $m_\chi$ and
$\delta$ are refitted the largest $q_0$ is the same within 0.13 for all
halos, for both priors. The best point moves along the direction that
leaves the spectrum unchanged: $v_{\min}(E_R)/v_{\max}$ in
Eq.~\eqref{eq:vmin} is the same when $\delta/v_{\max}$ and
$\mu_Tv_{\max}$ are held fixed, and at the best points these combinations
are constant to within 0.4\% and 2\% (for $^{131}$Xe). A larger $v_{\max}$ is thus
compensated by a larger splitting and a smaller mass. Between the extreme
escape speeds the best splitting moves by $23.5\,\keV$, more than twice
the width of its 68\% interval at a fixed halo, and the normalization
$\alpha$ changes by a factor of 2.2, because the benchmark samples
different parts of the tail of the speed distribution. The predicted
spectrum, by contrast, hardly changes. The rate of the low-energy lobe
stays within 2.45--2.58 recoils per tonne-year, its maximum at
37--$38\,\keV$, the selected events at 6.9--7.2 below and 0.8--1.0 above
$120\,\keV$, and the endpoint between 289 and $306\,\keV$.

The fits use the mean detector speed. Averaging the rate over the year
instead raises the two lobes by 19\% and 9\%, which lowers the fitted
normalization and reduces the ratio of the high- to the low-energy lobe
by 8\%.

These variations stay within the standard halo model. Because the
benchmark uses only the tail of the speed distribution, departures from a
truncated Maxwellian there could change the relative size of the two
lobes.

\section{Candidate Lagrangians and constraints}
\label{app:uv}

The benchmark is defined by its nucleon-level amplitude, which does not
determine the underlying theory. In this appendix we write the amplitude
as an effective Lagrangian, state the properties that any completion must
reproduce, and discuss candidate constructions for the light scalars, the
dark sector and the contact term, together with the constraints on them.

\subsection{Effective Lagrangian at the nucleon level}
\label{app:uv-eff}

Let $\chi_i$ and $\chi_f$ be Dirac fields of masses $m_\chi$ and
$m_\chi+\delta$, $N=p,n$ the nucleon fields and $\phi_k$ ($k=1,2$) real
scalars of mass $m_k$. The amplitude of Table~\ref{tab:benchmark} follows
at tree level from
\begin{align}
  \mathcal L_{\rm eff}={}&\sum_N\bigl[\mathcal C_6^N\,(\bar\chi_f\chi_i)(\bar NN)
   \nonumber\\
  &\quad+\mathcal C_8^N\,\partial_\mu(\bar\chi_f\chi_i)\,\partial^\mu(\bar NN)
   +{\rm h.c.}\bigr]\nonumber\\
  &-\sum_{k}\phi_k\bigl(\bar g_{\chi,k}\,\bar\chi_f\chi_i+{\rm h.c.}\bigr)
   -\sum_{k,N}\bar g_{N,k}\,\phi_k\,\bar NN ,
  \label{eq:uv-leff}
\end{align}
which gives the fitted amplitude
$\alpha\amp_N=\alpha F_{SS}^N(t)\,\basisamp_{SS}^{(1/2)}$ with
\begin{equation}
  \alpha F_{SS}^N(t)=\mathcal C_6^N+\mathcal C_8^N\,t
  +\sum_k\frac{\bar g_{\chi,k}\,\bar g_{N,k}}{m_k^2-t}.
  \label{eq:uv-F}
\end{equation}
Comparison with Eq.~\eqref{eq:F-ss-example} gives $\mathcal C_6^N=\alpha C d_{SS,0}^N$,
$\mathcal C_8^N=-\alpha C d_{SS,1}^N/\Lambda_{\rm ref}^2$ and
$\bar g_{\chi,k}\bar g_{N,k}=\alpha g_{\chi,k}^Sg_{N,k}^S$; the barred
couplings are the physical ones. The first two operators have dimension
six and eight. Table~\ref{tab:uv-coeff} lists the coefficients with their
isoscalar and isovector combinations, and Table~\ref{tab:uv-terms} the
contributions of the three terms to $c_1^N=\alpha F_{SS}^N(-q^2)$ at the two lobes.

\begin{table}[tbp]
  \caption{Coefficients of the effective Lagrangian of
  Eq.~\eqref{eq:uv-leff} for the benchmark, for protons and neutrons, and
  their isoscalar and isovector combinations, $(p\pm n)/2$.}
  \label{tab:uv-coeff}
  \begin{ruledtabular}
    \begin{tabular}{lrrrr}
      Coefficient & $p$ & $n$ & $(p+n)/2$ & $(p-n)/2$ \\
      \colrule
      $\mathcal C_6$ [$10^{-7}\,\GeV^{-2}$] & $0$ & $-4.12$ & $-2.06$ & $+2.06$ \\
      $\mathcal C_8$ [$10^{-5}\,\GeV^{-4}$] & $+2.45$ & $-3.13$ & $-0.34$ & $+2.79$ \\
      $\bar g_{\chi,1}\bar g_{N,1}$ [$10^{-8}$] & $+0.47$ & $+1.25$ & $+0.86$ & $-0.39$ \\
      $\bar g_{\chi,2}\bar g_{N,2}$ [$10^{-8}$] & $+1.31$ & $-3.19$ & $-0.94$ & $+2.25$
    \end{tabular}
  \end{ruledtabular}
\end{table}

\begin{table}[tbp]
  \caption{Contributions to $c_1^N$, in units of $10^{-6}\,\GeV^{-2}$, at
  the momentum transfers of the low-energy maximum and of the LZ event in
  $^{131}$Xe.}
  \label{tab:uv-terms}
  \begin{ruledtabular}
    \begin{tabular}{lrrrr}
      & \multicolumn{2}{c}{$q=0.096\,\GeV$} &
        \multicolumn{2}{c}{$q=0.246\,\GeV$} \\
      Term & $p$ & $n$ & $p$ & $n$ \\
      \colrule
      Contact, $\mathcal C_6+\mathcal C_8t$ & $-0.23$ & $-0.12$ & $-1.48$ & $+1.48$ \\
      Pole, $11\,\MeV$ & $+0.50$ & $+1.33$ & $+0.08$ & $+0.21$ \\
      Pole, $91\,\MeV$ & $+0.75$ & $-1.82$ & $+0.19$ & $-0.46$ \\
      Sum, $c_1^N$ & $+1.02$ & $-0.61$ & $-1.22$ & $+1.22$
    \end{tabular}
  \end{ruledtabular}
\end{table}

The size of a term in $c_1^p$ or $c_1^n$ does not by itself determine
its contribution to the xenon rate. To isolate the interference, we
integrate the true spectrum with the contact term alone, with the two
poles together and with all three terms, keeping the fitted normalization
fixed throughout. In that order the rates at 30--$55\,\keV$ are
17.99, 31.11 and 2.49 recoils per tonne-year. At 200--$260\,\keV$ they
are 0.447, 0.020 and 0.279. The contact and pole amplitudes therefore
interfere destructively in both windows.

The proton and neutron amplitudes also interfere within each
xenon isotope~\cite{Feng2011IVDM}, most strongly in the low-energy lobe
(Sec.~\ref{sec:benchmark}); at the candidate energy
$c_1^n/c_1^p\simeq-1.0$. Appendix~\ref{app:recoil-inputs} quantifies the
sensitivity to this ratio.

The isovector derivative coefficient defines a scale
$|(\mathcal C_8^p-\mathcal C_8^n)/2|^{-1/4}=13.8\,\GeV$.
The constant coefficients give $\mathcal C_6^p=0$ and
$|\mathcal C_6^n|^{-1/2}=1.6\,\TeV$.
Inferring a mediator mass or a range of validity for the contact
expansion requires a matching model and its couplings.

\subsection{Light scalars and their couplings to quarks}
\label{app:uv-quarks}

The nucleon couplings of a scalar that couples to the light quarks,
\begin{equation}
  \mathcal L_{\phi q}=-\sum_k\phi_k\bigl(y_{u,k}\,\bar uu
  +y_{d,k}\,\bar dd\bigr),
  \label{eq:uv-quark}
\end{equation}
are, in the isospin limit,
\begin{align}
  \bar g_{p,k}&=y_k^{(0)}\,g_S^{u+d}+y_k^{(1)}\,g_S^{u-d},\nonumber\\
  \bar g_{n,k}&=y_k^{(0)}\,g_S^{u+d}-y_k^{(1)}\,g_S^{u-d},
  \label{eq:uv-gN}
\end{align}
with $y_k^{(0,1)}=(y_{u,k}\pm y_{d,k})/2$. Here
$g_S^{u+d}=\langle N|\bar uu+\bar dd|N\rangle=\sigma_{\pi N}/\hat m$, with
$\sigma_{\pi N}$ the pion--nucleon sigma term and $\hat m=(m_u+m_d)/2$,
and $g_S^{u-d}=\langle p|\bar uu-\bar dd|p\rangle$ is the isovector scalar
charge. For $\sigma_{\pi N}\simeq59\,\MeV$~\cite{Hoferichter2015Sigma}
and light-quark masses of a few MeV, $g_S^{u+d}\simeq15$--20, whereas $g_S^{u-d}$
is of order one. The isoscalar matrix element is thus larger than the
isovector one by more than an order of magnitude, and
\begin{equation}
  \frac{y_k^{(0)}}{y_k^{(1)}}=
  \frac{\bar g_{p,k}+\bar g_{n,k}}{\bar g_{p,k}-\bar g_{n,k}}\,
  \frac{g_S^{u-d}}{g_S^{u+d}}
  \label{eq:uv-ratio}
\end{equation}
is about $-0.1$ for the $11\,\MeV$ scalar and $-0.02$ for the $91\,\MeV$
scalar. In this two-flavor realization, both mediators couple to up and down quarks
with opposite signs and comparable strengths. Additional strange-quark or
gluon terms would change the isoscalar matching. A pure Higgs portal, for
which $\bar g_p\simeq\bar g_n$, cannot produce either fitted residue.
One electroweak-invariant realization uses
$\phi_k\bar Q_L\tilde H u_R/\Lambda_5$ and
$\phi_k\bar Q_L H d_R/\Lambda_5$ with independent Wilson
coefficients~\cite{Batell2018FlavorSpecific}.

\subsection{Dark sector}
\label{app:uv-dark}

The minimal dark sector consists of the two Dirac states and their
off-diagonal couplings to the scalars,
\begin{equation}
  \mathcal L_\chi=\sum_{a=i,f}\bar\chi_a(i\gamma^\mu\partial_\mu-m_{\chi_a})\chi_a
  -\sum_k\phi_k\bigl(\bar g_{\chi,k}\,\bar\chi_f\chi_i+{\rm h.c.}\bigr),
  \label{eq:uv-dark}
\end{equation}
with $m_{\chi_f}-m_{\chi_i}=\delta$.

\emph{Off-diagonal couplings.} Diagonal couplings
$\phi_k\bar\chi_a\chi_a$ give elastic scattering, which has no velocity
threshold and is enhanced at low momentum transfer by the $11\,\MeV$
pole. With diagonal couplings equal to the off-diagonal ones, the elastic
rate in the LZ sample would be $2\times10^7$ times the endothermic one,
with 90\% of the selected events at 5--$20\,\keV$. For a common ratio
$\kappa$ of diagonal to off-diagonal couplings of the two scalars, the
recast gives
\begin{equation}
  |\kappa|<1.6\times10^{-4}
  \label{eq:uv-kappa}
\end{equation}
at $\Delta\chi^2=3.84$, with the nuisance parameters fixed at the
benchmark fit and only the extra elastic contribution varied. This
limit is conditional on those assumptions and on the low-energy response
of the recast (Sec.~\ref{sec:validation}).

One candidate symmetry in the dark sector is a parity under which $\chi_f$ and the
scalars are odd, $\chi_f\to-\chi_f$ and $\phi_k\to-\phi_k$.
In the symmetry limit this forbids both $\phi_k\bar\chi_a\chi_a$ and a mass term $\bar\chi_f\chi_i$.
If the parity acts on the quarks as the isospin reflection
$u\leftrightarrow d$, it is respected, in the isospin limit, by couplings
to the isovector density $\bar uu-\bar dd$. It is broken by the isoscalar
admixtures of Eq.~\eqref{eq:uv-ratio}: through the quark condensate an
isoscalar coupling gives the scalar an expectation value
$\langle\phi_k\rangle$, and hence a mass term
$-m_{fi}\,(\bar\chi_f\chi_i+{\rm h.c.})$ with
\begin{equation}
  m_{fi}=\sum_k\bar g_{\chi,k}\langle\phi_k\rangle
  =\sum_k\bar g_{\chi,k}\,\bar g_{N,k}^{(0)}\,
  \frac{f_\pi^2m_\pi^2}{\sigma_{\pi N}\,m_k^2}
  \label{eq:uv-mixing}
\end{equation}
to first order in the couplings. Here
$\bar g_{N,k}^{(0)}=(\bar g_{p,k}+\bar g_{n,k})/2$,
$f_\pi\simeq92\,\MeV$, and we have used the Gell-Mann--Oakes--Renner
relation~\cite{GellMannOakesRenner1968}. 
In this light-quark realization the condensate alone gives
$m_{fi}\simeq0.19\,\keV$, dominated by the lighter mediator. For real
couplings and small mixing it induces $|\kappa|\simeq2|m_{fi}|/\delta$.
Equation~\eqref{eq:uv-kappa} then requires a net mixing below about
$14\,\mathrm{eV}$. The condensate contribution thus exceeds this
bound by a factor of 14 and must be cancelled to 7\% by a counterterm or
another source of scalar tadpoles.

\emph{Mass splitting and decay.} For a Hermitian two-state mass matrix
with diagonal difference $\Delta_d$ the physical splitting is
$\sqrt{\Delta_d^2+4|m_{fi}|^2}$. With $|m_{fi}|<14\,\mathrm{eV}$ the
splitting must come from $\Delta_d$: a symmetry that equates the diagonal
masses would give $\delta=2|m_{fi}|<28\,\mathrm{eV}$ and turn the
transition couplings into diagonal ones in the mass basis.

The benchmark splitting closes the $\chi_f\to\chi_i e^+e^-$ channel.
The lifetime in other channels depends on the interactions of the dark
sector. For example, a transition dipole
\begin{equation}
  \mathcal L_\mu=\frac{\mu_\chi}{2}\bar\chi_f\sigma^{\mu\nu}\chi_i F_{\mu\nu}
  +{\rm h.c.}
  \label{eq:uv-dipole}
\end{equation}
gives $\Gamma(\chi_f\to\chi_i\gamma)\simeq|\mu_\chi|^2\delta^3/\pi$
for $\delta\ll m_\chi$. A moment of $4\times10^{-12}$ nuclear magnetons
corresponds to a lifetime of order $10^{12}\,$s.

\subsection{Origin of the contact term}
\label{app:uv-contact}

Expanding a single heavier scalar propagator gives
$\mathcal C_8^N/\mathcal C_6^N=1/m_3^2$. The proton coefficient instead
has $\mathcal C_6^p=0$ with $\mathcal C_8^p\ne0$; the neutron ratio
would give $m_3\simeq115\,\MeV$, within the recoil momentum range.
A heavy pole accompanied by an independent constant can generate the
derivative term through
\begin{equation}
 \frac{1}{m_3^2-t}-\frac{1}{m_3^2}=\frac{t}{m_3^2(m_3^2-t)} .
\end{equation}
The cancellation at zero momentum then requires an explanation.

A transition form factor gives a different origin for the zero.
For two orthogonal composite states, a constituent density whose
zero-momentum operator is proportional to the identity has vanishing
transition matrix element at $q=0$. For two $s$-wave states this transition form
factor begins at first order,
$F_{fi}(t)=\langle r^2\rangle_{fi}\,t/6+\mathcal O(t^2)$, where
$\langle r^2\rangle_{fi}$ is the mean-square transition radius.
This can generate the derivative term. The nonzero neutron constant
and the two pole residues require additional interactions.
Related composite and form-factor models are discussed in
Refs.~\cite{Alves2010CiDM,Feldstein2010FFDM}.

\subsection{Constraints on the scalars and on the heavier state}
\label{app:uv-constraints}

The pole residues fix $\bar g_{\chi,k}\bar g_{N,k}$, whereas cooling,
production and decay depend on the individual couplings. For illustration,
$|\bar g_{\chi,k}|=0.4$ gives nucleon couplings of order
$10^{-8}$--$10^{-7}$, within the cooling regions derived for equal proton
and neutron couplings~\cite{HardySokolovStubbs2025,Joseph2026SNScalars}.
For the $11\,\MeV$ scalar, Fig.~7 of
Ref.~\cite{Joseph2026SNScalars} puts the upper cooling boundary near
$8\times10^{-5}$. The excluded region in Fig.~6 of
Ref.~\cite{HardySokolovStubbs2025} extends to the upper edge of the plot
at this mass. Extrapolating the LSND production estimate of
Ref.~\cite{PospelovTsai2018} to $11\,\MeV$ and counting two-photon
decays inside the detector gives an upper coupling of order
$(2$--$6)\times10^{-5}$. This estimate depends on the production rate
and the diphoton width. At face value the supernova and LSND bounds leave
no window for the $11\,\MeV$ scalar. For the $91\,\MeV$ scalar, published
trapping estimates span roughly $3\times10^{-7}$ to $3\times10^{-6}$. Testing the two fitted
mediators requires using their respective ratios $\bar g_p/\bar g_n=0.38$
and $-0.41$ in the production and transport rates and specifying their
decay channels. Primordial nucleosynthesis further constrains a
long-lived scalar according to its abundance and visible decay
products~\cite{FradettePospelov2017}. If the light mediators were in
thermal contact with the visible plasma, their effect on primordial
element abundances and on the radiation density would also depend on
when they decoupled and where their entropy went. Giovanetti et
al.~\cite{Giovanetti2022LightDarkSectors} combined these observables for
sub-GeV dark matter coupled through a dark photon. Applying this type
of test to the IRIS scalars requires their thermal and decay history.

A local population of $\chi_f$ would scatter exothermically. At equal
incident densities the predicted selected exothermic yield is
$1.75\times10^4$ times the endothermic yield. Varying the excited
fraction alone, with the nuisance parameters fixed at the benchmark fit,
gives $f_{\rm exc}<7\times10^{-5}$ at $\Delta\chi^2=3.84$ in the recast.
De-excitation alone leaves relic fractions of at least
$7\times10^{-5}$--$2\times10^{-3}$ at this
mass~\cite{BatellPospelovRitz2009}, at or above this limit, so $\chi_f$
must decay, for example through the dipole of Eq.~\eqref{eq:uv-dipole}.
The recoil fit alone does not fix the relic abundance or lifetime.

\section{Comparison with the thermal higgsino}
\label{sec:comparison}

This appendix gives the details of the comparison of
Sec.~\ref{sec:predictions}. The neutral states of the higgsino form a
Majorana pair with an off-diagonal $Z$-exchange transition. The nuclear
matching of our amplitudes is validated for Dirac, complex-scalar and
complex-vector states with contact terms and scalar poles
(Sec.~\ref{sec:setup}, Appendix~\ref{app:recoil-inputs}), not for this transition, so we compare the two predicted true-recoil spectra at fixed input
parameters. At $|t|\ll m_Z^2$, gauge couplings fix the normalization of the
higgsino $\mathcal O_1$ transition. We take $c_1^n=G_F/\sqrt2$,
$c_1^p=-(1-4\sin^2\theta_W)c_1^n$ and $\sin^2\theta_W=0.23122$,
with the local higgsino density in the lower state. Both spectra use
the same halo and the same xenon $M$ responses
(Appendix~\ref{app:recoil-inputs}). We use GCN densities for
$^{128,129,130,131,132,134,136}$Xe and Helm form factors for the rare
$^{124,126}$Xe isotopes.
Table~\ref{tab:higgsino} lists the rates of the benchmark and of the higgsino in five windows of true recoil energy.

\begin{table}[tbp]
  \caption{True nuclear-recoil rates on natural xenon, in events per
  tonne-year, for the benchmark at its fitted normalization and for the
  pure higgsino of Ref.~\cite{FanReece2026Higgsino} at $m_\chi=1.1\,\TeV$
  with fixed gauge couplings. The first five rows precede detector
  response and selection. The last row estimates selected counts by
  applying the \href{https://doi.org/10.17182/hepdata.155182.v2/t4}{published
  WS2024 efficiency}~\cite{LZWS2024} to the
  combined $4.2\,$t\,yr exposure, with zero acceptance outside its
  tabulated range.}
  \label{tab:higgsino}
  \begin{ruledtabular}
    \begin{tabular}{lccc}
      & Benchmark & \multicolumn{2}{c}{Higgsino} \\
      $E_R$ [keV] & & $\delta=325\,\keV$ & $\delta=350\,\keV$ \\
      \colrule
      1--60 & 2.50 & 0 & 0 \\
      150--215 & 0.103 & 7.77 & 0.0328 \\
      215--270 & 0.240 & 1.26 & 0.0897 \\
      270--350 & 0.0132 & 6.72 & 1.11 \\
      350--590 & 0 & 3.43 & 0.478 \\
      \colrule
      LZ 2024, 4.2\,t\,yr & 9.8 & 0 & 0
    \end{tabular}
  \end{ruledtabular}
\end{table}

For $m_\chi=1.1\,\TeV$ and $\delta=(300,325,350)\,\keV$, the expected
higgsino yields at true energies of 215--$270\,\keV$ in $2.84\,$t\,yr
are 14.0, 3.57 and 0.255 recoils, respectively, before detector selection.
The result also depends on the nuclear response at high momentum
transfer. Replacing all isotope responses by Helm form factors raises the
rates in this window from 1.26 to 10.54 recoils per tonne-year at
$\delta=325\,\keV$ and from 0.0897 to 0.558 at $350\,\keV$. Thus both
the splitting and the nuclear input matter when comparing these
predictions with the extended LZ sample~\cite{LZExtended2026,FanReece2026Higgsino}.

\section{Agent search and classes of best-fitting amplitudes}
\label{sec:agent}

AI methods have recently been developed for
systematic searches of theory space in particle physics and cosmology.
\textsc{FERMIACC} and \textsc{ALBERT} target model building in particle
physics~\cite{Agrawal2026Fermiacc,Alexander2026Albert},
\texttt{llm4smeft} proposes combinations of effective field theory (EFT)
operators~\cite{Hammad2026SMEFT} and \texttt{CosmoAgent} explores
cosmological theories~\cite{Alexander2026CosmoAgent}.
Further examples include graph reinforcement learning for theories beyond
the Standard Model~\cite{Wojcik2025GraphRL} and \texttt{AMBer} for neutrino
flavor models~\cite{Baretz2026AMBer}.
Most of these approaches start from a Lagrangian or an operator basis: the
fields and interactions are specified first, and their observable
consequences are computed afterward. In a complementary application,
Hell and Thiele~\cite{HellThiele2026Algorithmic} coupled a language model
to the Maple computer algebra system to carry out cosmological
perturbation calculations in specified modified-gravity theories.

Here an AI agent proposes on-shell amplitudes in the representation of
Sec.~\ref{sec:amplitudes}, and a deterministic evaluator scores them
against the data. In two runs of the search, arms A and C, we
evaluated about $3.5\times10^5$ dark-matter parameter points with the
approximate LZ likelihood of Sec.~\ref{sec:likelihood}. The point with
the largest $q_0$ under the reference background model came from round
311 of arm C; it is the benchmark C311 of Sec.~\ref{sec:results}.
Figure~\ref{fig:overview} summarizes the analysis chain.
This appendix describes the search, its use of feedback from the data and the classes of amplitudes it found.

\subsection{Classes of best-fitting amplitudes}
\label{sec:overview}
The search covered 54 combinations, the coverage cells, of three spins, three kinematic
branches (elastic, endothermic and exothermic) and six interaction types: a single contact structure or
several, one pole or two, and a single contact structure or several
together with poles. The best-fitting
amplitudes fall into a few classes distinguished mainly by their kinematics.
Table~\ref{tab:classes} lists the best
amplitude of each class.

\begin{table*}[t]
  \caption{Best amplitude of each class found by the search, under the
  reference background model. The record gives the arm (A or C) and round
  of the campaign. $S$ is the number of selected signal events and
  $\Delta q_0^{(248)}$ the contribution of the bin that contains the
  $248\,\keV$ event. $q_0^{\rm flat}$ is $q_0$ of the same amplitude with the flat
  prior on $L_z$. The $q_0$ values are not calibrated; only
  the benchmark is calibrated (Sec.~\ref{sec:significance}). The covariants are
  those of Sec.~\ref{sec:setup} and Appendix~\ref{app:amplitudes}; VV
  denotes the contraction
  $(\bar u_{\chi_f}\gamma^\mu u_{\chi_i})(\bar u_N'\gamma_\mu u_N)$.}
  \label{tab:classes}
  \begin{ruledtabular}
    \begin{tabular}{llclrlcccc}
      Class & Record & Spin & $m_\chi$ & $\delta$ & Structure & $q_0$ &
        $q_0^{\rm flat}$ & $S$ & $\Delta q_0^{(248)}$ \\
      \colrule
      Light mediator, endothermic & C311 & $1/2$ & $156\,\GeV$ &
        $+170\,\keV$ & $\basisamp_{SS}^{(1/2)}$; poles at 11, $91\,\MeV$ &
        14.48 & 10.41 & 7.93 & 9.15 \\
      Light mediator, exothermic & C310 & 1 & $75\,\GeV$ & $-278\,\keV$ &
        $I\basisamp_S^{(0)}$, $I\basisamp_V^{(0)}$; poles at 11,
        $91\,\MeV$ & 12.09 & 9.07 & 5.88 & 10.51 \\
      Endothermic contact & C231 & $1/2$ & $265\,\GeV$ & $+148\,\keV$ &
        $\basisamp_{SS}^{(1/2)}$ & 10.63 & 7.25 & 6.96 & 8.64 \\
      Exothermic contact & A196 & $1/2$ & $21.2\,\TeV$ & $-165\,\keV$ &
        VV & 10.44 & 7.29 & 6.75 & 8.85 \\
      $^{136}$Xe kinematic edge & C49 & 0 & $360\,\GeV$ & $+313\,\keV$ &
        $\basisamp_S^{(0)}$, $\basisamp_V^{(0)}$; pole at $100\,\GeV$ &
        9.12 & 9.13 & 0.97 & 10.14 \\
      Low-mass exothermic & C52 & 0 & $7\,\GeV$ & $-4.17\,\MeV$ &
        $\basisamp_S^{(0)}$, $\basisamp_V^{(0)}$; pole at $200\,\GeV$ &
        8.96 & 8.97 & 0.97 & 9.99 \\
      Elastic & A185 & 1 & $3.57\,\TeV$ & 0 &
        $\basisamp_{22V}^{(1)}$; pole at $2.61\,\GeV$ & 8.82 & 6.67 & 6.36 & 8.48
    \end{tabular}
  \end{ruledtabular}
\end{table*}

The classes differ in what they describe besides the event bin (Sec.~\ref{sec:origin}). The kinematic-edge and low-mass exothermic classes predict
about one selected event, essentially the LZ event itself, and gain almost
nothing from the constraint terms. In the kinematic-edge class $\delta$
lies just below the endothermic endpoint for $^{136}$Xe, so that only this
isotope scatters, at $E_R\simeq230\,\keV$. The contact classes and the
exothermic light-mediator class predict six to seven events and gain
$\Delta q_0\simeq1.6$ from the constraint terms but little from other bins.
The benchmark gains 9.15 from the event bin, 3.60 from the other bins and
1.73 from the constraint terms; the last is the release of the pull on
$L_z$, which is $-1.31$ in the background-only fit and $-0.04$ with the
signal. The fit of its high-energy lobe alone gives 8.27
(Table~\ref{tab:overlap}), less than the event bin, because the 0.9
events that this lobe predicts in other bins reduce $q_0$ there by about one unit.
The best
elastic amplitude reaches $q_0=8.82$, below all the inelastic classes.
With the flat prior on $L_z$ the two classes that predict one event are
unchanged, at $q_0=9.1$ and 9.0, whereas the other classes lose 2.1--3.4
units and the benchmark 4.1. The benchmark then exceeds the next class by
1.3 units, against 2.4 with the measured prior.

Within the contact and kinematic-edge classes, amplitudes of different spin
reach almost the same $q_0$. The endothermic contact class contains Dirac
($q_0=10.63$), vector (10.62) and scalar (10.42) amplitudes, and the
kinematic-edge class scalar (9.12), vector (9.12) and Dirac (8.97) ones, so
the recast likelihood barely distinguishes the spin within these classes.
The amplitudes with the largest $q_0$, by contrast, share one structure: every round of
the search whose best amplitude exceeds $q_0=12.1$ under the reference
background has a Dirac amplitude with a scalar--scalar contact term and
scalar poles at $11\,\MeV$ and 91--$100\,\MeV$. The benchmark of
Sec.~\ref{sec:benchmark} is the best of them.

\subsection{Proposal and evaluation}
\label{sec:workflow}
Both arms use the deterministic evaluator of
Secs.~\ref{sec:amplitudes} and \ref{sec:analysis} and the same random
seed, 2026102802. Arm A and rounds 1--231 of arm C used
\texttt{claude-sonnet-5-5}; from round 232 arm C used
\texttt{gpt-6.2-astra}. At the start of each round the model receives the
available interactions, coverage by cell, prior results and remaining
budget. Arm A supplies summaries of the largest gains, losses and
residuals. Arm C also supplies the observed and expected counts and the
contribution to $q_0$ in each bin for the previous round's best candidate.

A proposal specifies a spin, kinematic branch, contact terms and up to
two scalar poles, or selects a background alternative from a fixed list.
For each valid dark-matter proposal in arm A, differential evolution
starts from the proposed point and 24 uniform draws and runs for up to
15 generations (400 points including the initial population). Arm C
evaluates 750 proposed points and 250 uniform draws in the same
structure, with feedback only after the batch. The evaluator checks each
point, computes its recoil spectrum and profiles the likelihood. The
best $q_0$ and its bin and constraint contributions are returned to the
next round. Invalid proposals consume a round, and numerical failures
are recorded separately from physical exclusions. The archived proposals
and parameter points allow the scores to be recomputed.

\subsection{Search campaign and coverage}
\label{sec:campaign}
The campaign has two arms with the same evaluator and data. Arm A ran 200
rounds and evaluated 73,200 parameter points. Arm C ran 313 rounds and
evaluated 273,003 points in three phases: rounds
1--197 under the original protocol, rounds 198--231 after the limit on the number of rounds had been raised, and rounds 232--313 with the second language model. In both
arms the agent first had to cover all 54 cells; after that, every fourth
proposal had to explore the least-covered cell with a structure not tried
before. Most of the structural variety came from these forced explorations.
In its free choices the agent mostly refined one structure per phase, the
exothermic vector--vector contact in arm A and the endothermic
scalar--scalar contact in the first phase of arm C.

The light-mediator structure of the benchmark appeared late, in the third
phase of arm C. Light scalar poles had been tried before, for example at
$50\,\MeV$ in round 35, and a pole at $11\,\MeV$ first appeared in round
249. The combination of the scalar--scalar contact with poles near 11 and
$90\,\MeV$ appeared in round 265, as a free choice of the agent, with
$q_0=11.54$. The agent's rationale in that
round refers directly to the bin maps: the fit gained most in the event bin and also in three low-energy bins, and a second pole
``with a mass comparable to xenon recoil momenta'', whose propagator varies
more slowly than that of the $11\,\MeV$ pole, could with an opposite
residue suppress the yield between the occupied recoil regions. This is the
interference structure of Sec.~\ref{sec:benchmark}. Refinements of this
structure reached $q_0=14.48$ in round 311. Before the light-mediator
structure appeared, the best $q_0$ of arm C was 10.42 after round 92, 10.60 after round 197 and 10.63 after round 231. Arm A reached 10.44; by round 92 arm C had evaluated about as many points as the whole of arm A.

Arm C used residuals from the observed data to choose later proposals.
The pseudo-experiments of Sec.~\ref{sec:significance} repeat the mass and
splitting scan at fixed interaction structure. A significance for the
entire campaign would require calibrating the adaptive selection of
structures as well.

\subsection{Controlled comparison of search methods}
\label{sec:benchmarks}
A pilot with matched budgets, run with the same evaluator version, compares search methods. Five methods
proposed structures in six slots per run, with 400 parameter points per
slot found by the same differential evolution: random structures, an
evolutionary structure search, and \texttt{claude-sonnet-5-5} with no
feedback, with scalar feedback ($q_0$ only) and with the full physics
feedback. Each method ran with two seeds. Table~\ref{tab:pilot} lists the
best $q_0$. The evolutionary search beat random structures for both seeds,
but no method was better than the others for both, and the language model with full feedback was the worst model condition for one seed and the best method for the other. With two seeds the pilot establishes neither an
advantage of the agent over the evolutionary baseline nor a benefit of the
physics feedback.

\begin{table}[tbp]
  \caption{Best $q_0$ in the matched-budget pilot: six proposal slots of
  400 parameter points per run, two seeds. The first seed of the
  scalar-feedback condition lost one slot to an infrastructure failure and
  is excluded from clean comparisons.}
  \label{tab:pilot}
  \begin{ruledtabular}
    \begin{tabular}{lcc}
      Structure proposals & Seed 1 & Seed 2 \\
      \colrule
      Random & 9.01 & 8.52 \\
      Evolutionary & 10.30 & 9.94 \\
      Language model, no feedback & 9.59 & 8.71 \\
      Language model, scalar feedback & (9.74) & 8.79 \\
      Language model, full feedback & 9.35 & 10.21
    \end{tabular}
  \end{ruledtabular}
\end{table}

The two arms of the campaign are not an ablation. Their budgets,
optimizers and information differ, arm C revised the feedback retained from earlier rounds at round 198 and changed its language model at round 232, and each arm is a single
trajectory. What the campaign shows is that the amplitude-first
representation, searched by an agent with residual feedback, can produce a
nontrivial candidate, the light-mediator interference structure, which is
not among the fixed-coefficient operator templates of the LZ
analysis~\cite{LZExtended2026}.

\bibliographystyle{apsrev4-2}
\bibliography{main}

\end{document}